# Detailed Design of a Runaway Electron Flux Probe for Measuring Runaway-Electron Parameters in Tokamaks

Soumitra Banerjee[1,2], Santosh P. Pandya[1], Bhargav Soni[1,3], Harshita Raj[1,2], H. L. Swami[1,3], Subhadip Das[1], Saurav Kumar[1], Rakesh L. Tanna[1] and Joydeep Ghosh[1,2]

*[1]Institute for Plasma Research, Bhat, Gandhinagar 382428, India.*
*[2]Homi Bhabha National Institute (HBNI), Training School Complex, Anushaktinagar, Mumbai-400094, India.*
*[3]ITER India, Institute for Plasma Research, Gandhinagar, India*

## Abstract

Direct detection of Runaway Electrons in tokamaks remains challenging due to their extremely high energies and the associated intense heat loads. These energetic electrons can significantly degrade plasma performance, cause severe damage to plasma-facing components, and pose risks to structural integrity, particularly during plasma disruptions. However, they also serve as valuable diagnostic tools for investigating magnetic fluctuations and instability dynamics. To explore this dual nature, a novel RE flux probe has been designed for the ADITYA-U tokamak. Dedicated RE-dominated plasma scenarios, characterized by high loop voltage and low plasma density, provide favourable conditions for studying RE dynamics. The probe is designed to interact directly with energetic electrons incident on its plasma-facing surface and estimate their flux. The multi-stage detector configuration provides partial energy discrimination through the differential responses of the scintillation stages, while the third detector provides a HXR reference for background subtraction. The probe design and performance are assessed using analytical calculations and Particle and Heavy Ion Transport code System (PHITS) Monte Carlo simulations. Experimental calibration and validation using monoenergetic electron beams are proposed as future work. The proposed diagnostic is intended to provide a compact platform for investigating RE characteristics in ADITYA-U and may be adapted for other energetic-electron environments, including accelerator-based electron beams and laboratory plasmas.

E-mail: soumitra.banerjee@ipr.res.in, banerjeesoumitra143@gmail.com

## 1. Introduction

In magnetic-confinement device, detection and characterization of Runaway Electrons (REs) in tokamaks is important as they carry a high relativistic kinetic energy (mega electron volts). These relativistic electrons can significantly degrade plasma performance if they are dominant in plasma discharge scenarios, and they can cause severe damage to plasma-facing-components (PFCs), and even pose risks to structural integrity, particularly in the plasma disruption scenarios.

The ADITYA-U tokamak is a medium-sized plasma confinement device with a major radius ($R_0$) of 0.75 m and a minor radius ($a_0$) of 0.25 m. Typical plasma parameters in ADITYA-U discharges are: toroidal magnetic field $B_T \approx$ 1–1.28 T, plasma current $I_p \approx$ 200–300 kA, electron temperature $T_e \approx$ 250–350 eV, and plasma density $n_e \approx (1-2) \times 10^{19}$ $m^{-3}$ [1].The dedicated RE dominated plasma discharges in ADITYA-U tokamak produced by high loop voltage and low plasma density, that provides favourable conditions for studying RE dynamics. In such scenarios, REs are produced during both the start-up and flat-top phases of plasma discharges in ADITYA-U tokamak [2]. Furthermore, magnetohydrodynamic (MHD) activities [3] and sawtooth oscillations [4] can also enhance RE generation through the strong induced electric fields associated with magnetic reconnection events, while the suppression of REs using the Local Vertical Magnetic Field (LVF) has also been investigated in the ADITYA-U tokamak [2].

The generation location, dynamics, and energy distribution of REs within the plasma remain relatively less explored. After interacting with plasma particles and/or plasma-facing components (PFCs), REs produces hard X-rays (HXRs), by means of thin target and thick target bremsstrahlung emission, respectively, that are typically measured outside the tokamak. Various diagnostic techniques have been employed for RE detection including synchrotron radiation measurements [5], where radiation emitted by confined REs is collected, Cherenkov radiation detection [6], in which photons are emitted when a charged particle travels through a transparent medium at a speed exceeding that of light in the same medium, Calorimetry probe for RE heat load measurement [7], and HXR detection outside the vacuum vessel resulting from thin- and thick-target bremsstrahlung interactions[8, 9]. Additional diagnostics include gamma-ray detector [10], photo-neutron detector [11], and electron cyclotron emission (ECE) [12] measurements. Existing runaway-electron (RE) diagnostics have several limitations in characterizing the RE energy distribution and flux. Hard X-ray (HXR) monitors and spectrometers provide information about RE activity through bremsstrahlung radiation; however, the RE energy distribution must be reconstructed indirectly from the measured photon spectrum using appropriate modelling. Furthermore, bremsstrahlung emission generally has a higher probability of producing low-energy photons than high-energy photons, resulting in relatively low photon counts at the high-energy end of the spectrum and consequently introducing statistical uncertainties in the reconstruction of the high-energy RE population. Synchrotron radiation diagnostics primarily provide information about the highly relativistic RE population (typically above approximately 15–20 MeV for visible/IR measurements under suitable conditions) and are strongly dependent on electron energy, pitch angle, magnetic-field strength and viewing geometry, limiting their sensitivity to the lower-energy part of the RE distribution. Cherenkov-based detectors provide direct detection of energetic electrons and multi-channel configurations allow discrimination between different energetic-electron populations. However, the interpretation of measured signals can be complicated by localized electron bunches, surface contamination and damage to the radiator. Direct deposition of RE energy can also lead to rapid detector degradation, while the large increase in RE flux during termination events may exceed the suitable operating range of these detectors. Photo-neutron diagnostics detect neutrons generated through photonuclear reactions induced by RE-generated bremsstrahlung photons, providing an indirect indication of sufficiently energetic RE losses; however, conventional neutron detectors do not provide continuous RE energy spectra and offer limited spatial localization. Similarly, conventional electron cyclotron emission (ECE) diagnostics are primarily sensitive to thermal and suprathermal electron populations, with limited sensitivity to highly relativistic REs. Consequently, despite their complementary capabilities for investigating confined and lost RE populations, these diagnostics do not individually provide comprehensive, spatially localized and energy-resolved measurements of runaway-electron flux.

Recently, scanning probes have also been developed for the direct detection of REs inside the plasma [13, 14, 15]. However, only a few studies have reported the direct measurements of REs and HXRs within the plasma region. To date, direct detection techniques for REs in tokamaks have advanced considerably, making it possible to measure their energy and pitch-angle distributions, as demonstrated in DIII-D [14] as well as in TCV [13]. However, these diagnostics detect REs only after they have escaped confinement and are lost from the plasma, where they eventually strike dedicated probes or specially designed plasma-facing tiles. The RE probe in TEXTOR, referred to as a high-energy electron crystal spectrometer, is capable of providing the total number of electrons falling on the probe and the energy distribution of runaways. These probes have great importance for the direct detection of REs and determining pitch angle, energy, and distribution**.** Despite the progress in runaway-electron diagnostics, direct measurements of the incident REs flux inside the plasma and simultaneous discrimination of RE and HXR contributions remain challenging. Most existing measurements either infer the RE population indirectly from radiation emitted after RE interactions with plasma-facing components or employ dedicated probes primarily for determining the energy or angular distribution of lost electrons. However, the measurement requirements depend on the application, and localized estimation of incident RE flux, partial energy discrimination, and assessment of the HXR contribution remain important considerations for the proposed ADITYA-U diagnostic. The present work addresses this measurement gap through a compact, plasma-insertable, multi-stage scintillation-based diagnostic concept. The proposed probe combines a graphite plasma-facing head, differential Stainless Steel (SS304L) shielding and three LYSO(Ce) scintillation crystal stages coupled to Silicon photomultiplier (SiPM) detectors. The first two stages provide different responses to incident energetic electrons, while the third stage acts as an HXR reference. This configuration is intended to enable estimation of the incident RE flux together with partial energy discrimination and HXR-background subtraction within a single localized diagnostic. The RE flux probe is being designed for localized measurements of REs in the Scrape-off Layer (SoL) and up to 3 cm inside the Last Closed Flux Surface (LCFS) in the ADITYA-U tokamak. The measured REs flux and energy characteristics can subsequently be used as inputs for estimating the potential energy deposition associated with energetic-electron losses on plasma-facing and vessel components. Such measurements could provide quantitative information for assessing REs mitigation strategies and the associated thermal loads. The proposed probe is intended to support quantitative and qualitative assessments of runaway-electron mitigation using LVF [2] in ADITYA-U. The RE flux probe will also be utilised during Inductively Driven solid particle Pellet Injection (IPI) in ADITYA-U [16] to understand the confinement and loss of REs, which gives more insight than other REs diagnostics in ADITYA-U.

Beyond its application to runaway-electron studies in tokamak plasmas, the developed flux probe has potential applicability to a broader range of energetic-electron diagnostics. Its compact design and capability for measuring high-energy electron flux make it potentially useful for investigating energetic-particle populations in magnetic-confinement fusion devices, accelerator and electron-beam facilities, laboratory plasma experiments, and space-plasma environments. In accelerator applications, similar diagnostics can be employed for monitoring energetic-electron beams and beam-loss-related particle fluxes, while in space-plasma studies, suitable adaptations of the probe could enable measurements of energetic electron populations in magnetized environments. The diagnostic concept may also be extended to high-energy-density plasma experiments for studying the transport and escape of energetic electrons. Thus, with appropriate modifications to the detector material, geometry, shielding, and energy range, the developed probe concept can serve as a versatile diagnostic platform for energetic-electron flux measurements across several plasma and accelerator environments.

This paper presents the engineering design and component-selection rationale for the proposed runaway-electron flux probe. The design assessment includes analytical estimates of particle energy deposition and thermal loading, ANSYS-based thermal analysis, and PHITS Monte Carlo simulations of electron transport, shielding, and detector response. The performance of the proposed three-stage detector configuration is evaluated computationally to assess its potential for partial discrimination of REs energies and estimation of the number of REs incident on the probe using differential detector responses and scintillation signals. The main contribution of this work is the engineering design and computational assessment of a compact, multi-stage runaway-electron flux probe for the ADITYA-U tokamak. The proposed configuration combines differential shielding and three scintillation detector stages to investigate incident runaway-electron flux, provide partial energy discrimination, and estimate the HXR background. The design is assessed using analytical calculations, thermal analysis, and PHITS Monte Carlo simulations, including evaluation of electron energy deposition and detector response. The work establishes a comprehensive engineering framework for the design, optimization, and performance validation of the proposed runaway-electron flux probe. The integrated analytical, thermal, and Monte Carlo assessments provide a systematic basis for optimizing the probe geometry, material selection, shielding configuration, and detector arrangement, thereby establishing its engineering suitability and predicted performance for runaway-electron measurements in tokamak environment.

The paper is organized as follows: Section 2 describes the ADITYA-Upgrade (ADITYA-U) tokamak; Section 3 discusses the estimation of runaway-electron parameters relevant to the ADITYA-U tokamak; Section 4 presents the design drivers and requirements for the proposed RE flux probe diagnostic; Section 5 describes the detailed design considerations and physics design of the RE flux probe; Section 6 presents the probe-head design; Section 7 describes the ceramic design to minimize the probability of electrical shorting; Section 8 presents the performance assessment of the RE flux probe using the PHITS code; Section 9 describes the secondary light detection system; Section 10 discusses the tokamak integration strategy; Section 11 presents the proposed calibration and validation methodology; Section 12 presents the discussion; and finally, Section 13 presents the conclusions.

## 2. ADITYA-Upgrade (ADITYA-U) tokamak

The first Indian tokamak, ADITYA, which has been in operation for over two decades, has been upgraded to ADITYA-U to advance plasma physics and fusion research. The upgraded device is configured to produce shaped plasmas in an open diverter configuration. The primary objective of ADITYA-U is to establish both the physics and technological foundations required for future ITER and DEMO reactors. To achieve this, dedicated experiments are conducted on REs generation and control, disruption prediction and mitigation, as well as plasma position control and confinement enhancement in shaped plasma configurations. Owing to its operational flexibility and diagnostic capabilities, ADITYA-U serves as an effective test bed for investigating RE dynamics, including their generation, diffusion, loss mechanisms, and mitigation strategies. Significant progress has been achieved in attaining circular plasma parameters close to the design specifications. Furthermore, plasma shaping experiments in lower single-null configurations have been successfully initiated, with ongoing efforts toward achieving double-null plasma operation. The key parameters of ADITYA-U are summarized in Table. 1.

A comprehensive set of diagnostics is employed to study REs in ADITYA-U. Their presence is primarily inferred through passive measurements of HXR emissions generated when REs interacts with plasma-facing components, particularly the limiter. These measurements are typically expressed in terms of total counts integrated over the energy range. A sodium iodide (NaI) scintillation detector ($3'' \text{ diameter} \times 3'' \text{ length}$ crystal) coupled with a photomultiplier tube (PMT) is positioned approximately 7 m from the vessel wall to detect HXRs arising from such interactions. Two such diagnostics are operated in both pulse-counting and flux modes.

***Table 1. Key parameters of ADITYA-U tokamak***

| Plasma Parameters | Value |
| --- | --- |
| Major Radius (R) | 0.75 m |
| Minor Radius (a) | 0.25 m |
| Number of TF coils | 20 |
| Plasma configuration | Circular Limiter |
| Plasma Start-up | Ohmic (inductive) |
| Plasma Current ($I_p$) | ~ 90-200 kA |
| Discharge Duration (t) | ~ 100-350 ms |
| Chord-averaged electron density ($n_e$) | ~ $1 - 3 \times 10^{19}$ $m^{-3}$ |
| Central Electron Temperature ($T_e$) | 500 eV |
| Stored Energy (W) | 3 kJ |
| Edge Safety Factor ($q_{edge}$) | 3.5-5.5 |
| Peak Toroidal Magnetic Field ($B_T$) | 1.42 T |

For the investigation of suprathermal electrons produced during standard discharges as well as lower hybrid current drive (LHCD) experiments, a collimated Cadmium Telluride (CdTe) detector is utilized to measure HXRs originating from the limiter region. This detector enables energy-resolved measurements in the range of 20–200 keV. The resulting pulse-height spectra clearly demonstrate the presence of suprathermal electrons during the LHCD phase of plasma discharges [17]. In the ADITYA-U tokamak, a $LaBr_3$-based HXR spectrometer operating in the energy range of 75 keV to 4 MeV provides time-resolved measurements of photon energy and count rate [9]. In contrast to HXR diagnostics, which primarily depend on RE energy, electron cyclotron emission (ECE) is sensitive to both the energy and pitch angle of REs, analogous to synchrotron emission. Consequently, analysis of ECE signals provides valuable insights into pitch angle scattering (PAS) processes, particularly in ADITYA-U plasmas [12]. In low-density discharges, where the plasma is optically thin, the ECE signal predominantly reflects cyclotron radiation from suprathermal electrons rather than the bulk electron temperature. Accordingly, ECE diagnostics have been effectively employed to investigate pitch angle scattering of energetic electrons in the ADITYA-U tokamak [18].

## 3. Estimation of RE parameters in the ADITYA-U tokamak

In designing the RE flux probe for the ADITYA-U tokamak, several key parameters should be considered, among which the expected REs energy range and current range are the primary quantities to be estimated. Electrons in the plasma experience a drag force due to collisions with the background plasma, while the parallel electric field exerts an accelerating force. When these forces balance at a critical velocity, electrons exceeding this threshold are continuously accelerated and become REs [19]. For the ADITYA-U tokamak, the critical velocity for transition into the into the runaway regime is estimated as

$$V_{cr} = \sqrt{\frac{e^3 n_e ln\lambda (2+Z_{eff})}{4\pi \boldsymbol{\varepsilon}_0^2 m_e \mathrm{E}||}} = 4 \times 10^7 \text{ m/s} \sim 0.14 \text{ c} \text{ ................ (1)}$$

Where, e is the fundamental electron charge, $n_e$ ($\sim 10^{19} \text{ m}^{-3}$) is the electron density, $\ln\lambda$ ($\sim 13$) is the coulomb logarithmic, $m_e$ is the mass of electron, $\mathrm{E}||$ is the parallel electric field ($\sim 1.3 \text{ V/m}$), $Z_{eff}$ is the effective charge in plasma ($\sim 1.3$). The corresponding critical energy is given by

$$W_{cr} = \frac{1}{2} m_e v_{cr}^2 \approx \frac{2.2(2+Z_{eff}) n_e (10^{19} m^{-3})}{\mathrm{E}||\left(\frac{V}{m}\right)} \text{ keV} = 5 \text{ keV} \text{ ................ (2)}$$

Indicating that electrons must possess a minimum kinetic energy of approximately 5 keV to enter the runaway regime. This condition is valid when $W_{cr} > T_e$ [20], which is satisfied in ADITYA-U plasmas. The electric field at which the high-energy tail of the electron distribution begins to run away is defined as the critical electric field. For ADITYA-U, this value is estimated to be [21],

$$E_{cr} = \frac{e^3 n_e Z_{eff} ln\lambda}{4\pi\boldsymbol{\varepsilon}_0^2 m_e v_{th}^2} = 0.021 \text{ V/m} \quad ................ (3)$$

Where, $v_{th}$ is the thermal velocity of the electron (for REs $v_{th} \sim c$). Also, if the electric field value is high enough so that the thermal electrons become runaway, it is called the Dreicer field, expressed as,

$$E_d = \frac{ne^3 ln\lambda}{4\pi\boldsymbol{\varepsilon}_0^2 T_e} = \frac{m_e c^2 E_{cr}}{T_e} \approx 53 \frac{V}{m} \quad ................ (4)$$

Where, $T_e$ is the electron temperature, 200 eV taken for ADITYA-U. For the ADITYA-U tokamak, the toroidal electric field values during the start-up and flat-top phases are 12.7 V/m and 1.27 V/m, respectively. In practice, when the ratios are, $\frac{\mathrm{E}||}{E_{cr}} >> 1$ and $\frac{\mathrm{E}||}{E_d} > 1\%$ to 2%, we can see substantial REs generation [22].

During the start-up phase of the discharge, the relatively high loop voltage facilitates the generation of REs. As the plasma current increases and closed flux surfaces are established, REs becomes well confined and can gain substantial energy. If confinement persists during the start-up phase, RE energies can reach up to ~ 30 MeV over the course of the discharge under theoretical estimation. In contrast, during the flat-top phase, where the loop voltage is lower, newly generated REs are typically limited to energies of ~ 10 MeV. The maximum energy of REs in ADITYA-U is constrained by several mechanisms, including orbit drift effects, magnetic field ripple, synchrotron radiation losses and plasma instabilities which can lead to REs deconfinement and loss to the limiter or vessel wall. The orbit drift limit yields a maximum energy of ~ 22 MeV and the synchrotron radiation limit is estimated to be ~ 18 MeV, while magnetic ripple effects restrict the energy to ~11 MeV. Considering these constraints, the effective REs energy range in ADITYA-U can be reasonably taken as 5 keV to 11 MeV, which is consistent with experimental observations using HXR-spectrometry, where maximum energy of the HXR photons detected in the range of 5 MeV to 10 MeV. Thus after application of de-convolution technique (i.e unfolding of the HXR spectra) to reconstruct REs energy distribution function, one can expect maximum REs energy ~ 11 MeV [8].

Comparative studies with other tokamaks, such as JET [23] and DIII-D [24], indicate that the RE current $I_{RE}$ can reach up to ~ 50% of the total plasma current during disruptions. For ADITYA-U, previous estimates suggest that the REs current ranges from approximately 100 A to 60 kA [25, 26]. Based on these observations, a representative RE current range of $I_{RE} \approx$ 1–10kA has been adopted for the detailed design of the RE flux probe. The following Table. 2 summarized the expected REs parameters in ADITYA-U tokamak for REs dominated plasma scenarios.

***Table 2: REs parameters in ADITYA-U tokamak***

| RE Parameters | Range of Estimated/Expected Values |
| --- | --- |
| Critical Electric Field ($E_{cr}$) | 0.021 V/m |
| Dreicer Electric Field ($E_d$) | 53 V/m |
| RE Energy ($E_{RE}$) | ~ 5 keV – 11 MeV |
| RE Current ($I_{RE}$) | ~ 1 kA to 10 kA |

## 4. Design drivers and requirements for the RE Flux Probe diagnostic

Due to the limited space and available port-plugs around the tokamak to access the plasma, it is envisaged to install a REs probe at single toroidal location. The probe is designed to penetrate a few centimetres into the plasma while withstanding the associated heat load. It will be installed at a fixed toroidal location with the capability for radial motion (inward and outward). To simplify the design, the probe is intended to operate without an active cooling system, which imposes constraints on the maximum insertion depth and its ability to endure the heat load over the entire discharge duration. Furthermore, the probe assembly does not support rapid retraction; therefore, it remains at a fixed radial position throughout the discharge, this may result in increase of thermal loading. This also imposes constraint of the Ultra High Vacuum (UHV) compatibility of in-vessel components of the REs probe that maintain vacuum level $\lesssim 10^{-6}$ Pa. During the tokamak baking cycle, the vacuum-vessel is heated up to 423.15 K for a few days and, hence, the REs probe assembly should be designed to taken into account this temperature and duration conditions [27].

The estimation of heat flux is a critical factor in evaluating the durability of the RE flux probe in ADITYA-U. Both thermal electron heat load and the contribution from REs must be assessed to determine the total heat deposition. The maximum heat load due to thermal particles is estimated at the LCFS and at a radial location of 0.22 m inside the plasma. Based on previous studies, an insertion depth of up to 0.03 m inside the plasma is considered, beyond which ion sputtering and mechanical deformation are expected to become significant. At the LCFS [$r = a_0(0.25m)$], considering plasma parameters [28], $n_e = 1 \times 10^{18}$ $m^{-3}$, $T_e$ = 15 eV,sound speed $C_s = 3 \times 10^4$ m/s and probe surface area S = 0.0086 $m^2$, the total heat deposited over an exposure time of 100 ms is estimated as [29] $Q = 10\ n_e\ S\ T_e\ C_s\ \Delta t$ = 0.4 kJ. Assuming an initial temperature of 303.15 K, the corresponding final probe temperature is approximately 359 K. At a radial position of 0.22 m inside the plasma, with parameters $n_e = 1 \times 10^{19}$ $m^{-3}$, $T_e$ = 50 eV, $C_s = 3 \times 10^4$ m/s and the same probe area, the heat deposition over 100 ms increases to $Q = 10\ n_e\ S\ T_e\ C_s\ \Delta t$ = 2.25 kJ. Under these conditions, the probe temperature is estimated to rise to approximately 588.15 K. The heat deposition due to REs is also a relevant consideration; however, owing to their relatively low density and the absence of disruption-generated RE beams in the ADITYA-U tokamak, this contribution can be reasonably neglected.

From the perspective of RE energy measurements, the probe is expected to detect REs in the range of 5 keV to 11 MeV, as discussed earlier. However, practical design limitations may restrict the detectable energy range. Previous studies on direct RE detection probes in tokamaks such as TEXTOR [15], GOLEM [30], COMPASS [31] and HL-2M [6] have shown that such probes typically exhibit a lower energy cut-off, detecting only electrons above a certain threshold. Additionally, the permissible insertion depth into the plasma is limited, beyond which the probe cannot survive due to excessive thermal and particle loads and can perturb tokamak plasma operation as well. Therefore, the probe design must carefully account for these constraints and address them appropriately. Expected lower bound of the RE current $I_{RE}$ ~ 1 kA and hence RE density can be calculated assuming the REs are distributed uniformly across the poloidal cross-section of the probe:

$$I_{RE} = N_{RE}.e.c.\pi.r_{RE}^{2}.\kappa \text{ ................ (5)}$$

$$N_{RE} = \frac{I_{RE}}{\mathrm{e\ c}\ \Pi\ r_{RE}^{2}\ \mathrm{k}} = \frac{10^{3}}{e\ c\ \Pi\ (0.25)^{2}\ 1} \approx 10^{13}/\mathrm{m}^{3} \text{ ................ (6)}$$

Here, $N_{RE}$ is the RE density, $r_{RE}$ is the RE beam radius, $\kappa$ is the elongation parameter and c is the light speed.

## 5. Detailed design considerations for the RE Flux Probe and physics design

### 5.1 Design Consideration for RE Flux Probe

The schematic layout of the probe is shown in Fig. 1. The probe consists of four main components: shielding material (a), scintillation crystals (c), a filter assembly (b and d), silicon photomultiplier (SiPM) detector (e) and ceramic base (f). The shielding is positioned facing the plasma, enclosing the remaining components. REs can penetrate the shielding and interact with the first scintillation crystal, while thermal electrons and ambient light are effectively suppressed; however, HXRs are able to pass through. The second and third crystals are embedded within a filter block of varying thickness. The first crystal detects both REs and HXRs, including contributions from background radiation and bremsstrahlung produced as REs traverse the shielding and filter materials. The second crystal primarily responds to higher-energy REs ($\gtrsim$3 MeV) along with HXRs. In contrast, the third crystal, located deeper within the filter, is effectively shielded from REs and therefore detects only HXRs.

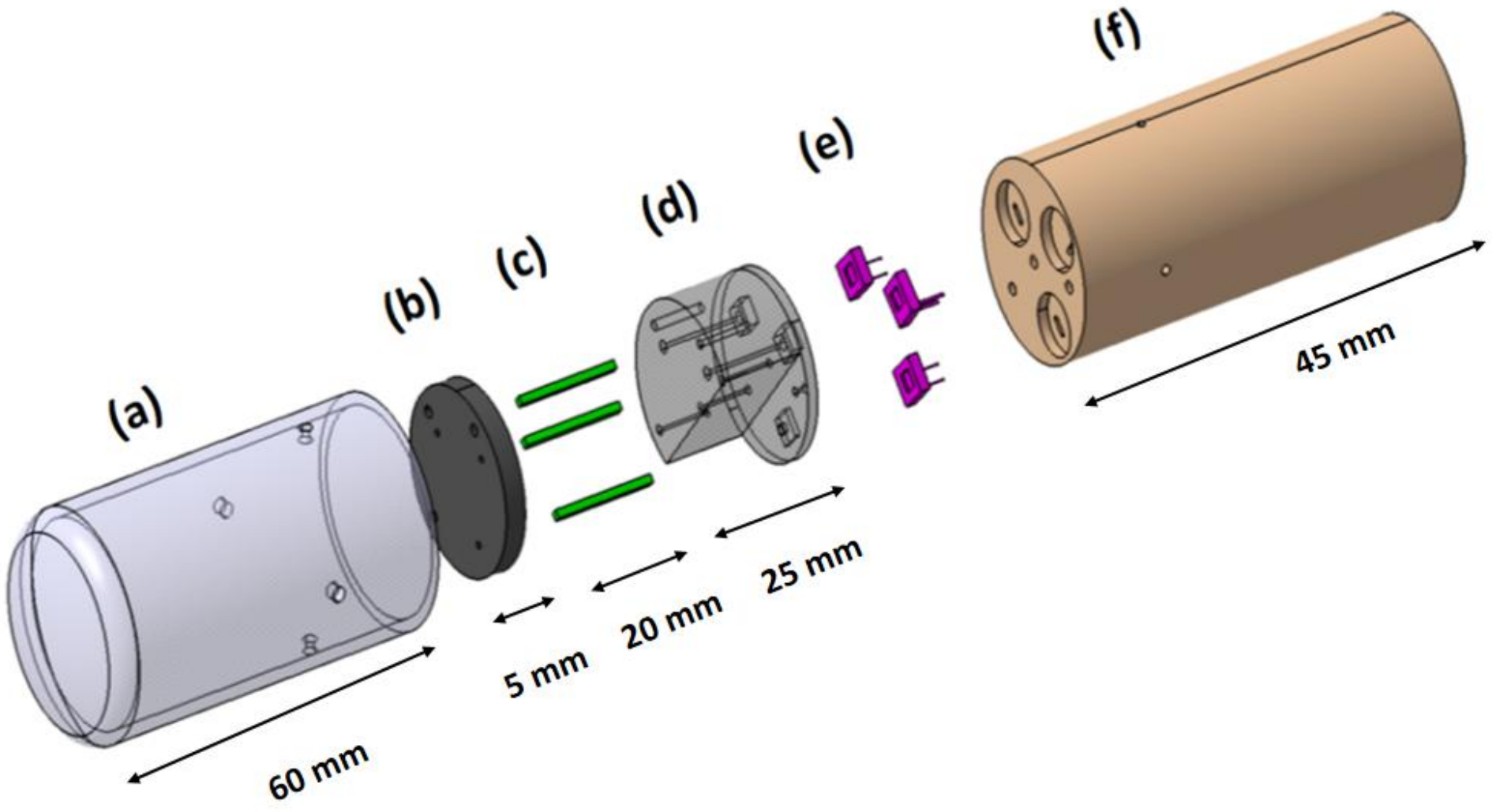

***Fig 1: Schematic illustration of the RE flux probe showing the graphite shielding(a), SS304L filter assembly(b &d), LYSO(Ce) scintillation crystals (c), SiPM detector (e), and ceramic support structure (f)***

The dimensions and thicknesses of the LYSO crystals were optimized to ensure a sufficiently high light output, resulting in a signal-to-noise ratio (SNR) much greater than unity while maintaining an energy deposition of approximately 1 MeV. The typical size of the ports on the ADITYA-U tokamak vacuum vessel ranges from 35 CF (ConFlat Flange) to 200 CF. As the larger diagnostic ports are already occupied by plasma diagnostics required for tokamak operation, only a 63 CF port is presently available for the installation of the RE flux probe. This limits the system to the use of a linear-motion vacuum feed-through compatible with the 63 CF flange. In addition, insertion of a probe with a large lateral dimension into the plasma can perturb the discharge. Therefore, in the present design, the probe diameter (lateral size) has been limited to $\leq 35$ mm.

## 5.2 Choosing the shielding material of the probe head

Selection of the shielding material for the RE probe head is one of the critical aspects of the design as it requires to withstand high heat-flux as well as permeable material to allow high energetic electrons to reach detectors located inside the probe. This selection of the material is inspired from the different materials that are employed as a Plasma Facing Components (PFCs) in tokamaks such as limiter and diverter. The PFC material selected based on their ability to withstand extreme plasma-facing conditions. The primary criteria for material selection include high thermal conductivity to handle intense heat flux, strong resistance to particle bombardment and erosion, low outgassing properties in the ultra-high vacuum (UHV) condition and low sputtering yield to minimize plasma contamination. Consequently, the choice of material varies across devices depending on their operational requirements and design constraints. For example, tungsten is used in ITER [32] and ASDEX Upgrade [33] due to its high melting point and low sputtering yield, while molybdenum, employed in EAST [34], offers a balance between thermal performance and mechanical strength. In contrast, the ADITYA-U tokamak utilizes graphite as a limiter tile material, which is favoured for its excellent thermal shock resistance and low atomic number, thereby reducing radiative losses in the plasma core.

For the design of the RE probe head in ADITYA-U tokamak, various candidate materials have been evaluated, and their relevant physical and thermal properties are summarized in Table. 3 collected from the reference [35, 36, 37, 38, 39, 40, 41, 42]. Based on this analysis, fusion-grade graphite has been selected as the plasma-facing material for the RE probe due to its favourable physical and chemical characteristics under tokamak operating conditions.

***Table 3: Characteristics of proposed shielding materials***

| Material | Melting Point (K) | Density (kg/$m^3$) | Porosity ( % ) | Erosion Atoms/$m^2$/s | Outgassing $Pa·m^3/s·m^2$ |
| --- | --- | --- | --- | --- | --- |
| Graphite | 4000 | 2265 | 10-20 | $10^{21} - 10^{22}$ | ~$10^{-6}$ to $10^{-7}$ |
| Tungsten | 3695 | 19350 | <1 | $10^{17} - 10^{18}$ | ~$10^{-8}$ to $10^{-9}$ |
| Beryllium | 1560 | 1845 | 1–5 | $10^{20} - 10^{21}$ | ~$10^{-7}$ to $10^{-8}$ |
| Molybdenum | 2896 | 10223 | <1 | $10^{18} - 10^{19}$ | ~$10^{-8}$ to $10^{-9}$ |
| SS-304L | 1723 | 7930 | <1 | $10^{20} - 10^{21}$ | ~$10^{-7}$ to $10^{-8}$ |

Graphite is a high-purity, high-strength material capable of maintaining structural integrity under rapid thermal transients. Its low coefficient of thermal expansion, combined with high thermal conductivity, provides excellent thermal shock resistance, enabling it to withstand repeated heating and cooling cycles without significant degradation. Additionally, its chemical stability and corrosion resistance ensure durability in reactive plasma and vacuum environments. The intrinsic microstructure of graphite, characterized by microscopic porosity, allows high-energy REs to penetrate with relatively low scattering and energy loss, while attenuating low-energy background particles and ambient radiation. This selective attenuation improves the signal-to-noise ratio, thereby enhancing the accuracy of RE flux and energy measurements.

Another important parameter for the selection of the probe shielding material is radiative cooling rates of the material. Radiative losses become significant when the RE probe is positioned near the last closed flux surface (LCFS) or within approximately 3 cm inside the plasma, as the exposed probe surface directly interacts with the plasma. Therefore, it is essential to estimate the radiative power loss associated with the probe surface material. In the ADITYA-U tokamak, when the probe is located at the LCFS, the plasma density is approximately $10^{18}\ \mathrm{m}^{-3}$ with an electron temperature in the range of 1–15 eV. At a radial position of 22 cm, the density increases to about $10^{19}\ \mathrm{m}^{-3}$, while the temperature rises to ~ 50 eV. Fig 2. Shows radiative power cooling rates at $r = 0.22\ m$ of the different shielding material considered in the design. At the edge density (~ $10^{18}\ \mathrm{m}^{-3}$), these cooling rates decrease slightly (< 10%); however, the overall trend remains unchanged.

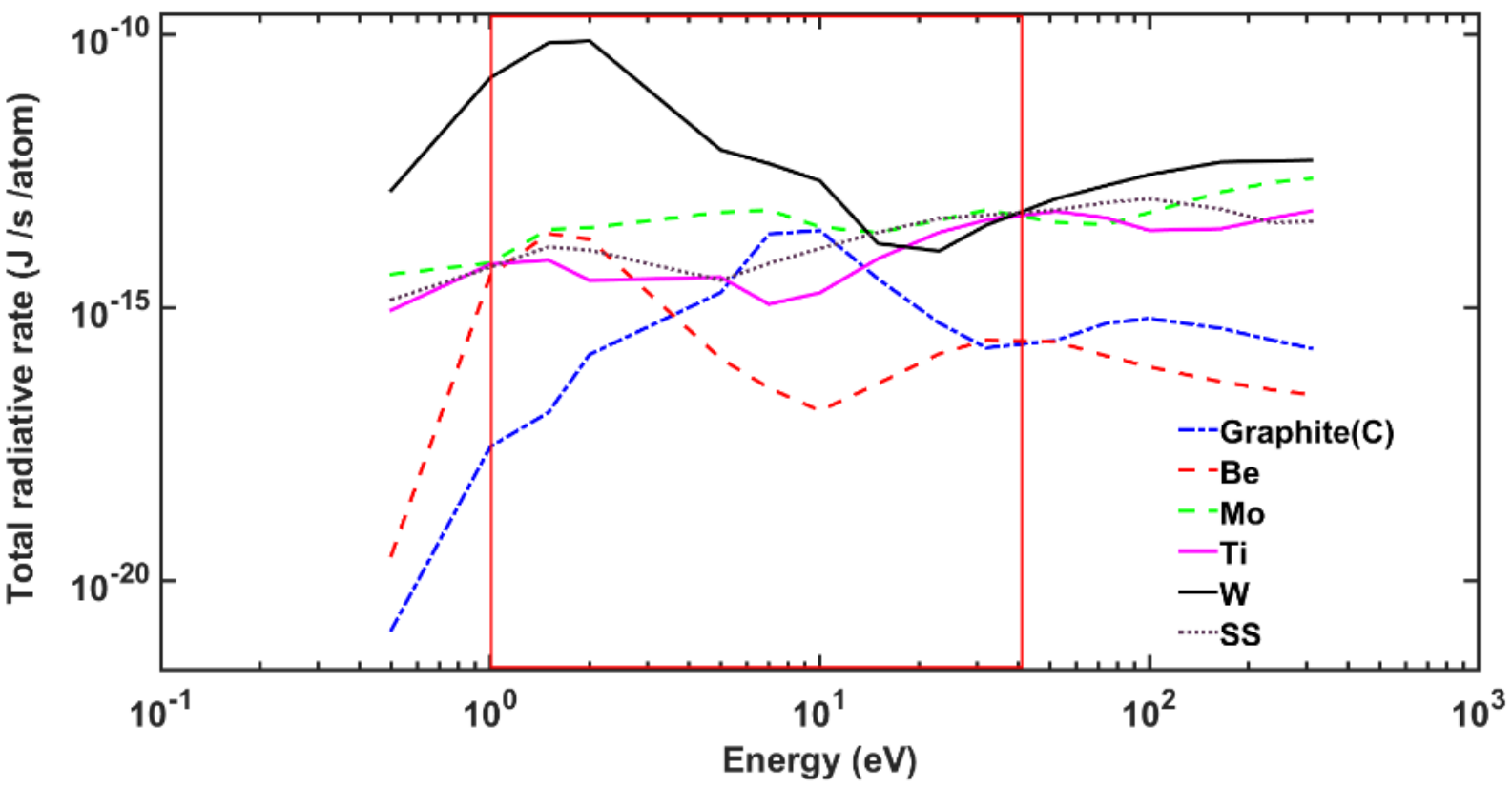

***Fig 2: Radiative power cooling rates of candidate shielding materials as a function of electron temperature under ADITYA-U edge plasma conditions***

At LCFS conditions, beryllium (Be) and graphite exhibit low radiative power cooling rates as shown in Fig. 2 for the temperature range ~1 eV to 50 eV, making them suitable candidates, while titanium (Ti) shows comparatively acceptable performance. However, at deeper radial locations (e.g., 0.22 m), only Be and graphite maintain sufficiently low radiative impact, making them the preferred materials for probe shielding. Between Graphite and Be, Graphite has high porosity, which enables the penetration of REs better inside the probe, allowing them to reach up to the scintillation crystals. Considering the combined requirements of thermal, mechanical, radiative and high energy electron penetration efficiency (porosity) performance, graphite emerges as the most suitable choice for the RE probe shielding head material in the ADITYA-U tokamak.

## 5.3 Optimization of Thickness for Graphite Housing: The Penetration of REs through Graphite Shielding by analytical and simulation modelling

To evaluate the penetration of REs through graphite shielding, updated data from reference [43] is utilized. This report provides refined stopping power and range data for charged particles, including electrons. The energy loss (dE) per unit path length (dx) of charged particles in a material is described by the Bethe–Bloch formalism:

$$-\frac{1}{\rho}\frac{dE}{dx} = \left(\frac{e^2}{4\pi\varepsilon_0}\right)^2 \frac{4\pi Z^2 N_A Z}{m_e v^2 A} \ln\left(\frac{\gamma^2 m_e v^3}{Z e^2 \Omega}\right) \quad (7)$$

where $\rho$ is the density of the target material, e is the elementary charge, $\varepsilon_0$ is the permittivity of free space, Z is the atomic charge number of the incident particle, $N_A$ is Avogadro’s number, A is the atomic mass of the medium, $m_e$ is the electron mass, v is the particle velocity, $\gamma$ is the Lorentz factor, and $\Omega$ represents a characteristic frequency associated with energy loss processes. This formulation describes the rate of energy loss of charged particles as they traverse through a medium. Fig. 3 illustrates the corresponding energy loss, expressed in terms of the stopping power of electrons in graphite.

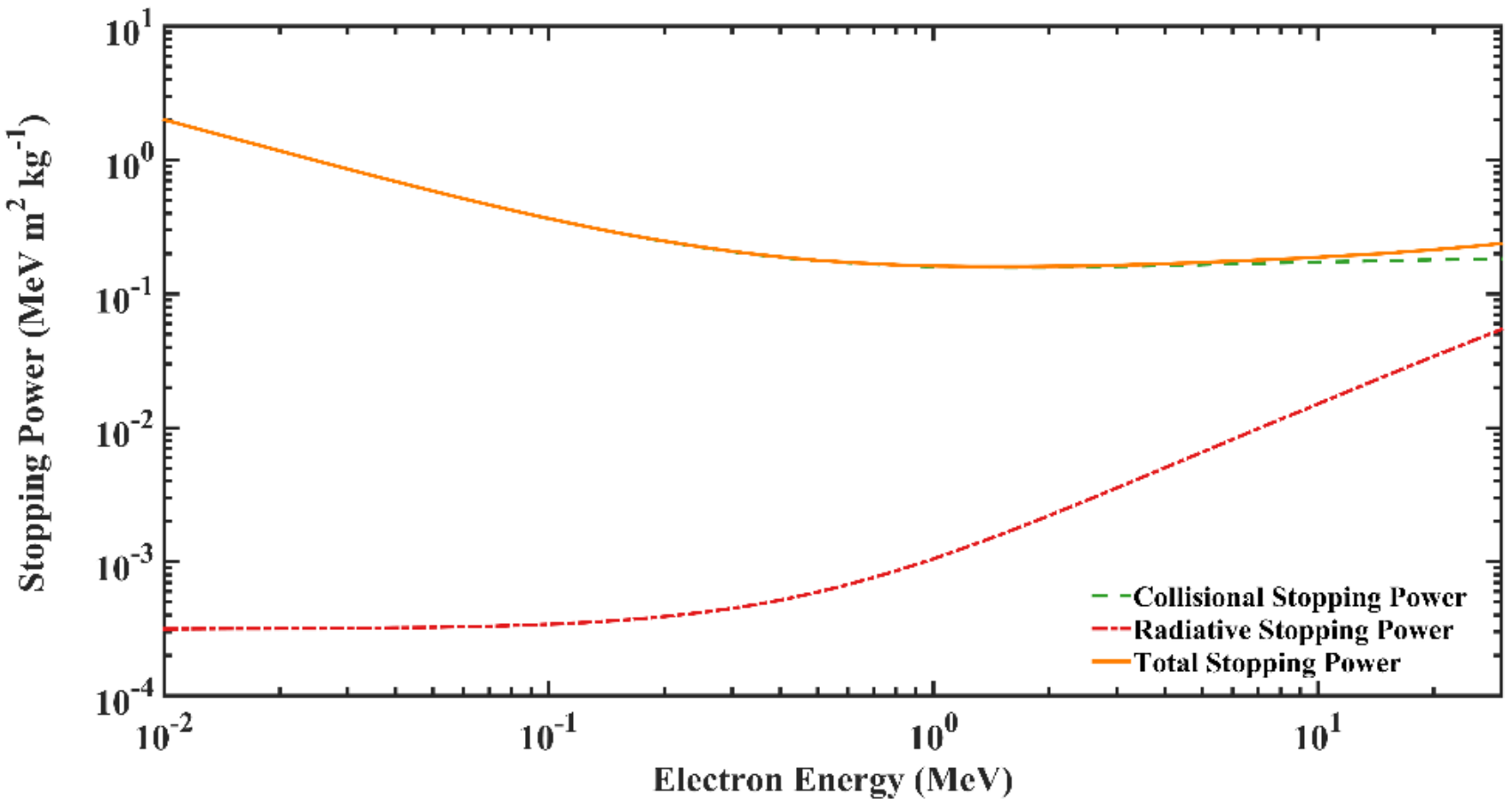

***Fig 3. Stopping power of electrons in graphite calculated using NIST electron interaction data***

Fig. 4 illustrates the variation of the ratio of final to initial energy of REs as a function of graphite shielding thickness for incident energies ranging from 0.5 MeV to 15 MeV.

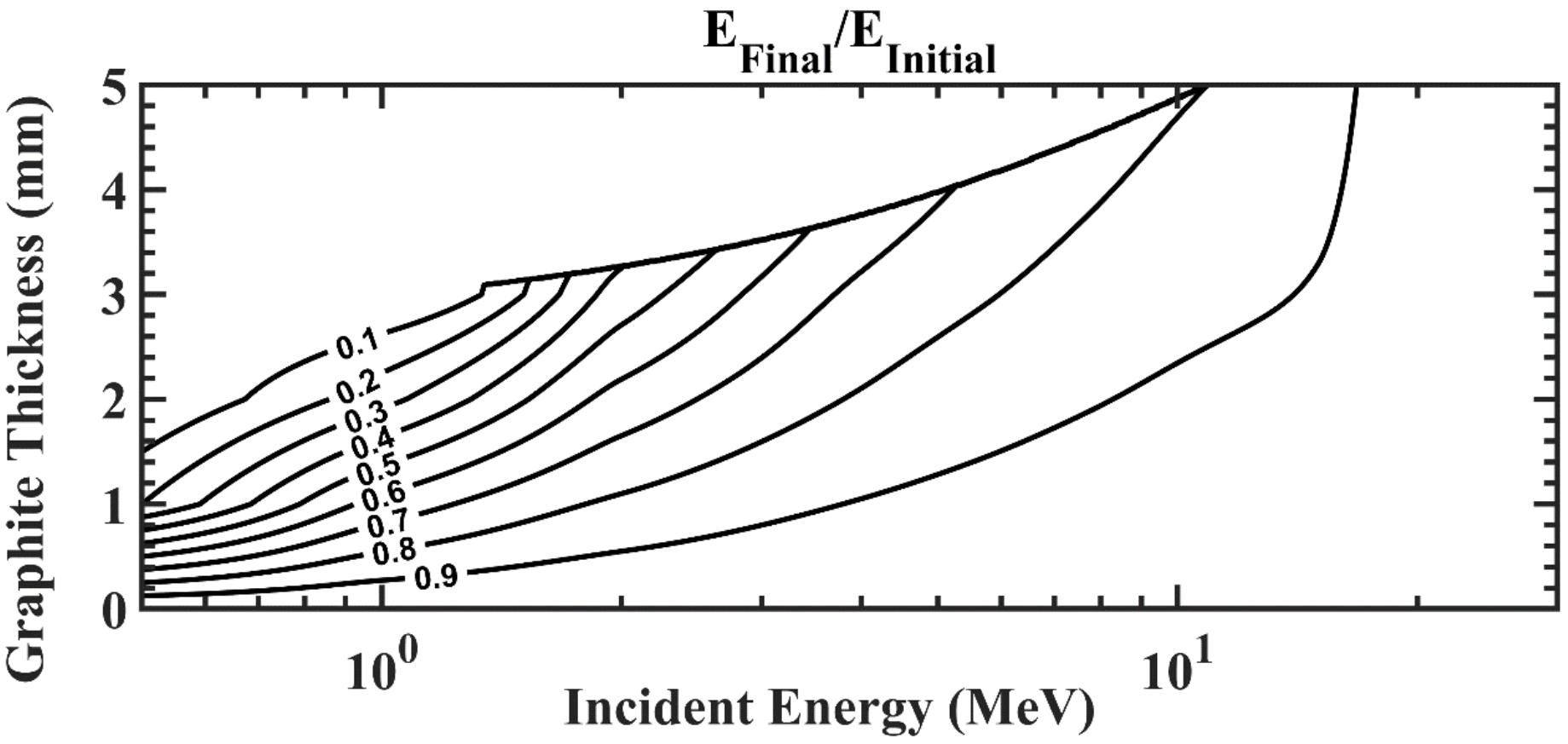

***Fig 4. Ratio of final to initial electron energy after transmission through graphite shielding for different incident electron energies and shielding thicknesses***

The results indicate that for a graphite thickness of 1 mm, most high-energy REs traverse the material with minimal energy loss, whereas electrons with energies around 500 keV lose approximately 80% of their initial energy.

REs with energies above 1 MeV experience less than 20% energy loss for this thickness. As the shielding thickness increases, the energy loss becomes more pronounced; for example, at a thickness of 5 mm, 5 MeV electrons lose nearly 40% of their energy.

To ensure effective detection of REs with energies $\geq$ 1 MeV while maintaining adequate mechanical strength and thermal resilience, an optimal graphite shielding thickness of 2 mm has been selected. Although thinner layers ($\leq$ 1 mm) would permit the transmission of lower-energy electrons (~ 200 keV), structural integrity and heat load considerations favour the use of a 2 mm graphite shield. This shielding thickness sets the lower detection threshold of the RE flux probe at approximately 750 keV. Consequently, only REs with energies above 750 keV can penetrate the graphite shield and be detected by the LYSO scintillation crystals.

## 5.4 Selection of the scintillation crystal for the RE-Flux Probe

The selection of scintillation crystals for the RE flux probe requires careful consideration of key physical properties, including decay time, light yield, and material density. The decay time is particularly important for achieving high temporal resolution, which is necessary to resolve fast transient phenomena associated with RE dynamics. The light yield determines the number of photons produced per unit deposited energy and directly influences the signal-to-noise ratio, thereby affecting detection accuracy, especially under low-signal or high-background conditions. Material density is another critical parameter, as both HXRs and REs deposit energy more effectively in high-density media, resulting in improved energy absorption and enhanced detection efficiency. Since the RE flux probe is inserted directly into the tokamak vacuum vessel, the scintillator must also satisfy practical operational requirements. Although the probe operates under ultra-high-vacuum during plasma discharges, it is exposed to atmospheric conditions during maintenance and between experimental campaigns. Therefore, the selected scintillation material must be non-hygroscopic to prevent degradation due to moisture absorption, which can lead to reduced transparency, diminished light output, and long-term instability. Hygroscopic scintillator-crystal requires hermetic shielding all around and hence more space requires inside the available probe volume and difficult accommodate all components together. Furthermore, efficient signal detection requires spectral compatibility between the scintillator emission and the photodetector response. The probe employs silicon photomultipliers (SiPMs), to work in the vicinity of the high magnetic field of the tokamak, which exhibit peak quantum efficiency in the wavelength range of 400–500 nm. Accordingly, the scintillator should emit in the near-UV to visible region, preferably within 400–450 nm, to maximize photon detection efficiency. Table-4 summarized characteristics of a few proposed scintillation materials [44].

Based on a comparative evaluation of key parameters including decay time, light yield, density, hygroscopic nature, and emission wavelength, as shown in Table. 4, an optimal scintillation material must be selected to satisfy the strict requirements of the RE flux probe.

***Table. 4 : Characteristics of proposed scintillation materials***

| **Crystal** | **LYSO(Ce)** | **BGO** | **LaBr3(Ce)** | **NaI(TI)** |
| --- | --- | --- | --- | --- |
| **Density** ($kg/m^3$) | 7150 | 7130 | 5080 | 3670 |
| **Hygroscopic behaviour** | No | No | Yes | Yes |
| **Peak Wavelength (nm)** | 420 | 480 | 380 | 415 |
| **Refractive Index** | 1.81 | 2.15 | 1.9 | 1.85 |
| $Z_{eff}$ | 66 | 74 | 47 | 50 |
| **Decay Time (ns)** | 36 | 300 | 16 | 250 |
| **Light Yield (photons/MeV)** | 33000 | 10000 | 63000 | 38000 |

Among the candidate materials, LYSO(Ce) (lutetium–yttrium oxyorthosilicate) is identified as the most suitable choice because it combines several desirable characteristics: a short decay time (36 ns), a light yield of 33,000 photons/MeV, a density of 7150 $kg/m^3$, which supports efficient energy deposition by REs and HXRs, non-hygroscopic behaviour that ensures environmental stability, and an emission peak at approximately 420 nm, which is well matched to the spectral response of silicon photomultipliers (SiPMs). These properties make LYSO(Ce) a suitable scintillator for RE flux measurements in tokamak environments.

LYSO(Ce) exhibits a high scintillation light output with limited secondary radiation and can detect gamma rays, electrons, and positrons. Its light output remains stable, with variations within approximately 10%, for gamma-ray energies above 100 keV and over a broad range of electron energies. The energy deposited in the crystal varies gradually over the electron energy range of 100 keV to 25 MeV, with electron-induced signals being up to two orders of magnitude higher than those produced by gamma rays of comparable energy [45]. This difference arises because electrons deposit a larger fraction of their kinetic energy within the crystal, resulting in a higher scintillation light output. Both analytical calculations and simulation results indicate that, for electron energies above approximately 4 MeV, the deposited energy approaches a nearly constant value of approximately 1.2 MeV for the specified crystal cross-sectional area. Consequently, the total RE flux incident on the probe can be estimated, with an uncertainty of approximately 10%, arising primarily from contributions from lower-energy electrons.

The absorbed energy in the first LYSO(Ce) crystal, with a length of 20 mm and a cross-sectional area of 2 $mm^2$, was analytically estimated using both light [46] and heavy particle [47] energy loss formulations, together with NIST data [48], to model the energy deposition characteristics within the crystal. The length of the crystal is estimated on the basis of the scrape-of-layer (SoL) length as well as the requirement to achieve a higher signal-to-noise ratio. In ADITYA-U, the SoL length is approximately 10 mm and increases to about 20 mm following gas puffing used for fuelling [49]. Therefore, to investigate the dynamics of REs before and after gas puffing within the SoL, the crystal length is chosen accordingly. Also, when the probe crosses the SoL to measure the REs inside LCFS, it is ensured that only the crystal enters the plasma, while the SiPM detector remains outside. The crystal cross-section is selected based on the requirement that the electron energy absorption should be approximately 1 MeV. Due to mechanical constraints, the crystal cross-section is fixed at 2 $mm^2$, resulting in an estimated absorbed energy of about 1.2 MeV.

While these analytical approaches provide useful estimates, they do not fully capture the complex interaction processes of REs within the material. To complement the analytical estimates and account for detailed particle–matter interactions, Monte Carlo simulations were carried out using the PHITS code [50]. The simulation results further demonstrate that the deposited energy in the crystal remains largely independent of the incident RE energy.

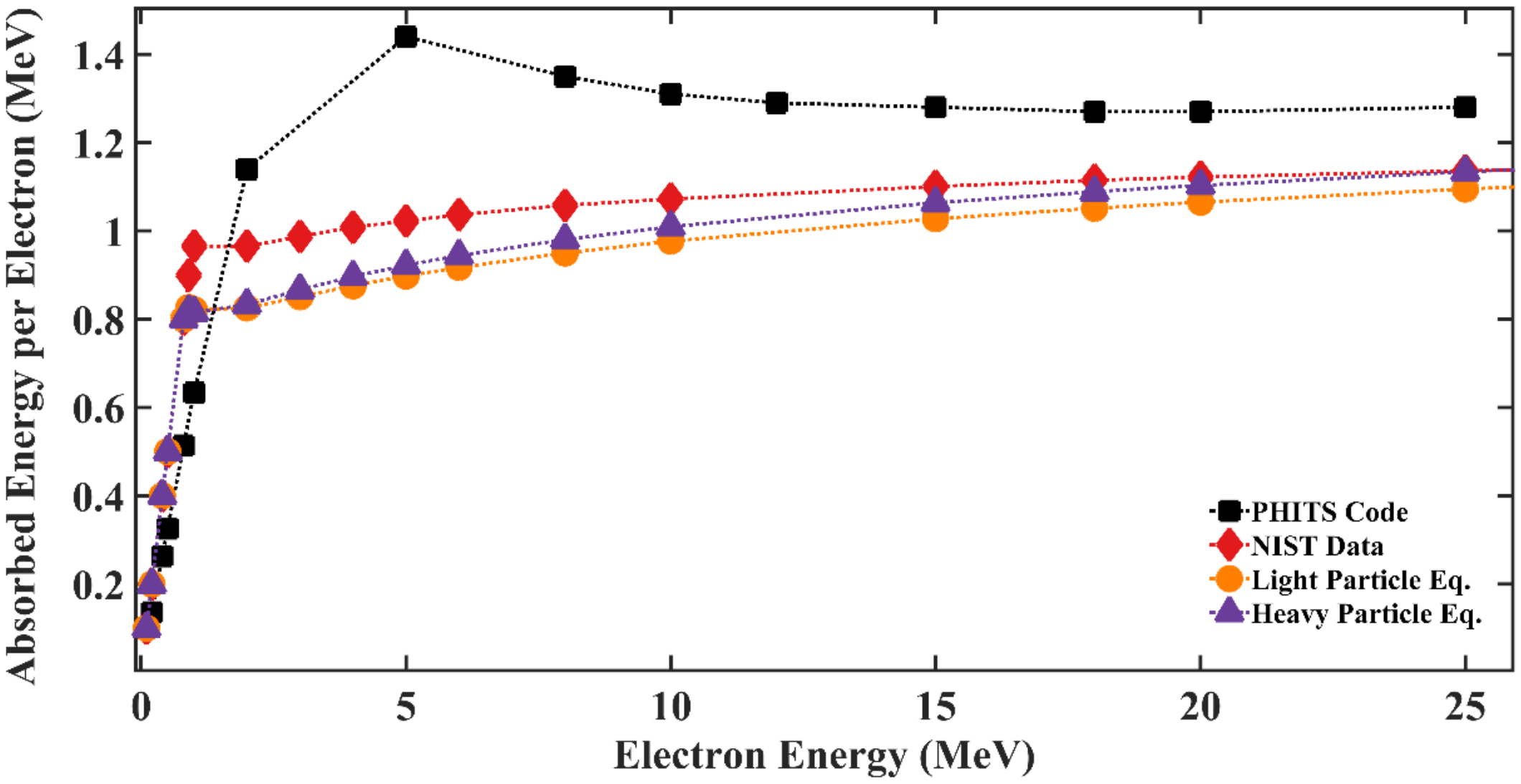

***Fig 5. Energy deposited in the LYSO(Ce) scintillator as a function of incident electron energy obtained from analytical calculations and PHITS simulations***

Both analytical and simulation results, as illustrated in the Fig. 5, indicate that for REs with energies exceeding ~ 4 MeV, the deposited energy in the LYSO(Ce) crystal approaches a saturation value of approximately 1.2 MeV. The resulting scintillation light intensity follows a linear relationship, $I = \alpha . n$, where $\alpha$ represents the light output per incident electron and n denotes the number of electrons interacting with the crystal. This linearity between deposited energy and emitted light enables accurate quantitative estimation of the incident particle flux. In addition, the LYSO(Ce) scintillator-crystal possess comparatively low refractive index which helps to increase relatively more light output than the other crystals having high refractive index to efficiently couple light with the SiPM detector. Considering the above advantages, LYSO(Ce) scintillator has been chosen for the RE-probe development.

## 5.5 Choosing the filter material for the RE flux probe

The RE-probe employees total of three LYSO(Ce) scintillator-crystals for the energy discrimination. To ensure effective isolation between the three detection stages of the RE flux probe, a filter (housing) material is incorporated between the scintillation crystals and the upper cap of the probe. This housing prevents REs with energies below 3 MeV to reach the second detector from either the top or lateral directions, thereby allowing only higher-energy REs (> 3 MeV) and HXRs to interact with the second LYSO(Ce) crystal. The third crystal is further protected by an additional filter designed to completely block REs, permitting only HXRs to reach it. In this configuration, the first crystal measures the combined contribution of REs and HXRs, the second crystal records signals from REs with energies above 3 MeV along with HXRs, and the third crystal responds exclusively to HXRs.

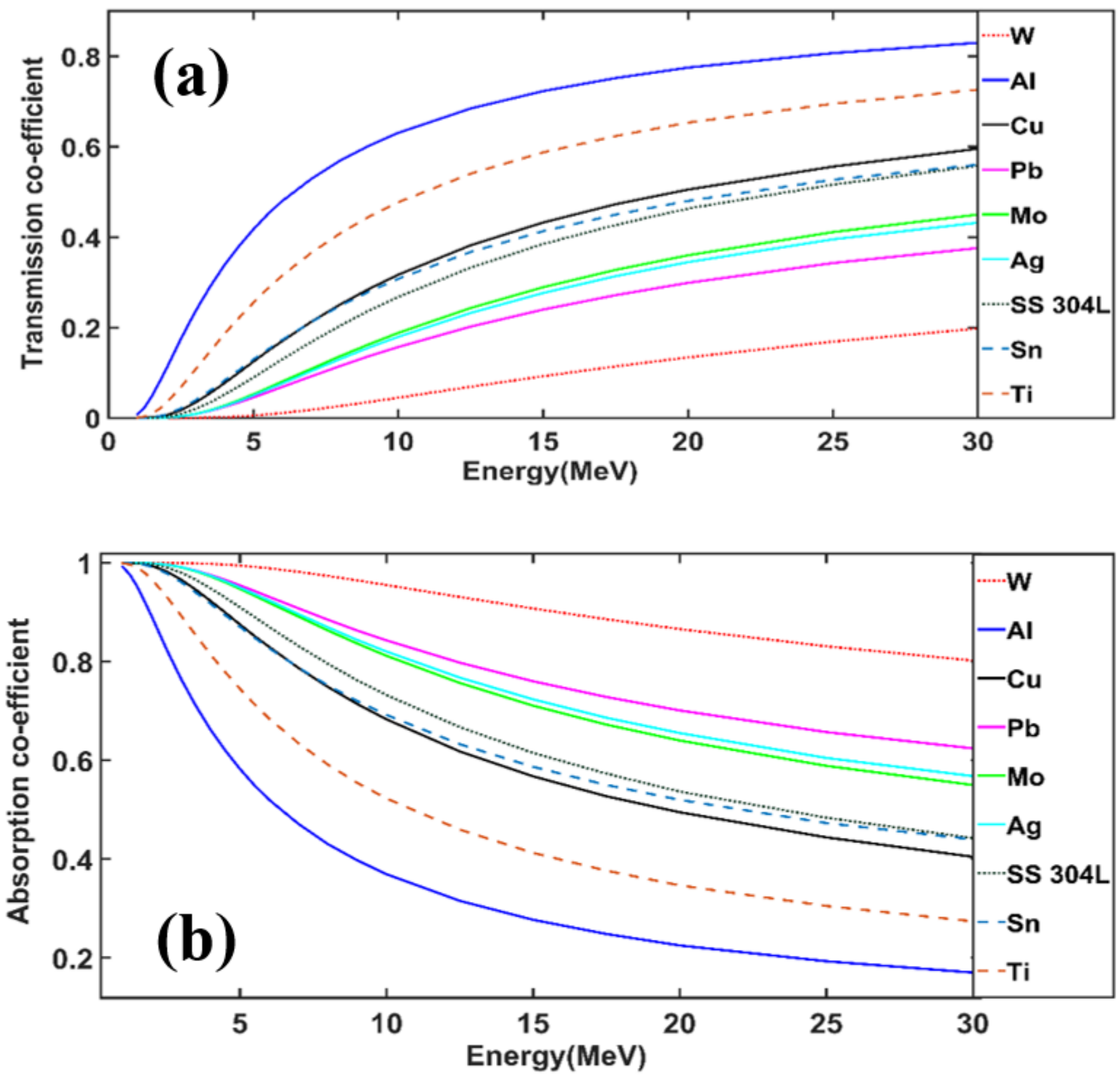

***Fig 6: Calculated (a) transmission and (b) absorption coefficients for candidate filter materials as a function of electron energy*.**

This differential detection approach enables effective separation of RE and HXR signals, facilitating estimation of the RE flux. The 3 MeV cutoff for the second crystal was selected based on experimental observations from HXR spectrometer measurements [9] and the ITER prototype HXR detector [8]. These measurements show that although the HXR spectrum extends up to approximately 10 MeV, the photon population decreases rapidly with increasing energy, falling to about (1/e) of its peak value near 3 MeV. Consequently, 3 MeV was chosen as the cutoff energy for the second crystal, enabling it to reject the majority of lower-energy HXR photons while remaining sensitive to high-energy REs.

To realize the filter housing design, a systematic study was conducted to identify the most suitable material for the filter housing. The candidate materials considered include tungsten (W), aluminum (Al), copper (Cu), lead (Pb), molybdenum (Mo), silver (Ag), stainless steel (SS 304L), tin (Sn), and titanium (Ti).

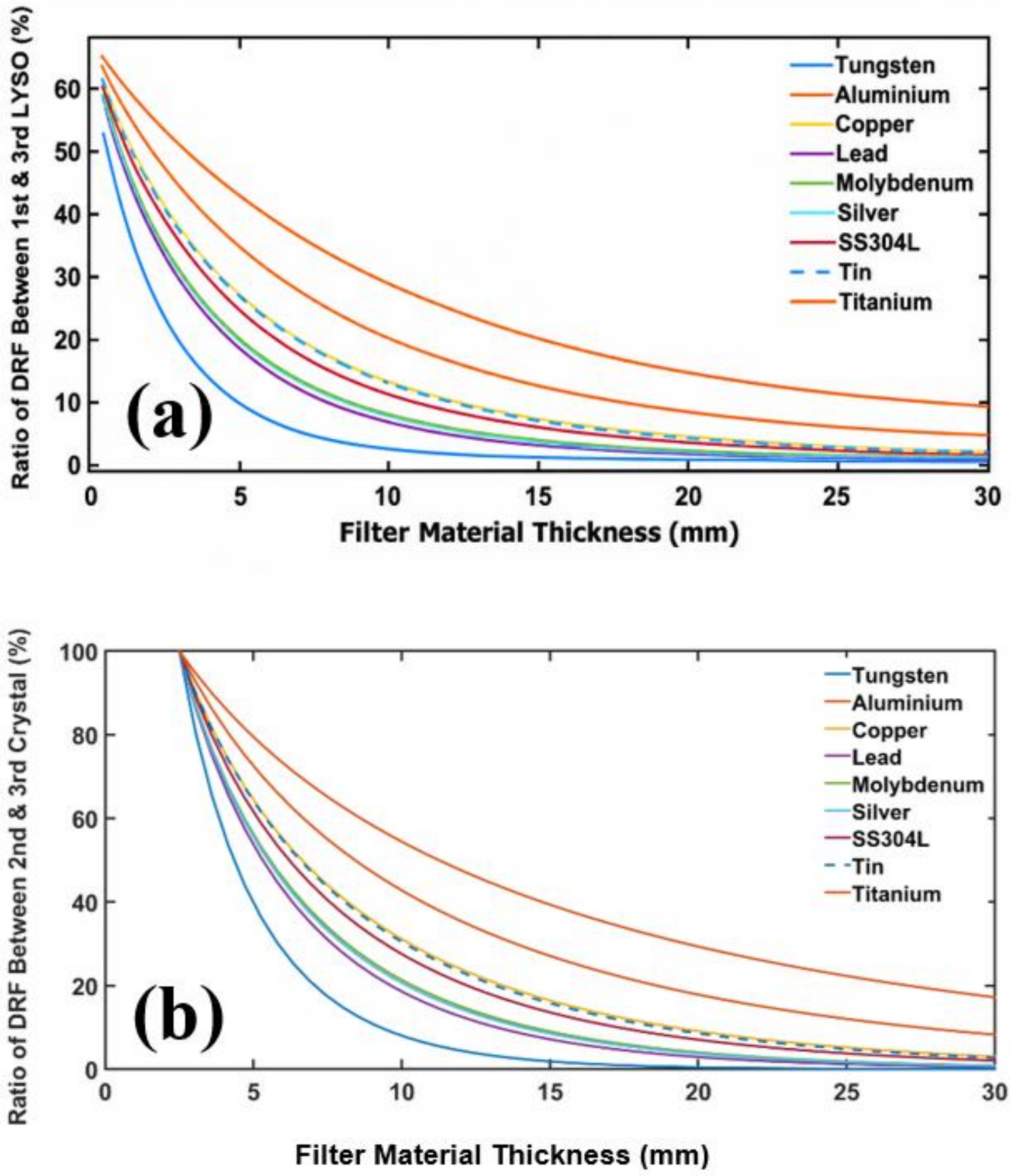

***Fig 7. (a) Ratios of detector response functions (DRFs) for different filter materials: (a) first-to-third crystal response ratio and (b) second-to-third crystal response ratio as a function of filter thickness***

The DRFs for the three crystals can be expressed as:

$$DRF_{1st_{LYSO}} = T_{Graphite} \times A_{1st_{LYSO}} \text{ ................ (8)}$$

$$DRF_{2nd_{LYSO}} = T_{Graphite} \times T1_{filter_material} \times A_{2nd_{LYSO}} \text{ ................ (9)}$$

$$DRF_{3rd_{LYSO}} = T_{Graphite} \times T2_{filter_material} \times A_{3rd_{LYSO}} \text{ ................ (10)}$$

Where, $T_{Graphite}$ represents the transmission co-efficient of REs through the graphite housing, $T_{filter_material}$ denotes the transmission co-efficient through the filter material of specified thickness (T1 and T2 have different thickness), and $A_{1st_{LYSO}}, A_{2nd_{LYSO}} \text{ and } A_{3rd_{LYSO}}$ correspond to the absorption co-efficient of the respective LYSO crystals.

This layered DRF formulation enables separation of RE and HXR contributions. Specifically, the third crystal provides a reference measurement of HXR background, while the difference between the signals of the first and third, as well as the second and third crystals, allows estimation of the RE flux. The analytical evaluation of the DRF ratios, defined as $\frac{DRF_{1st_{LYSO}}}{DRF_{3rd_{LYSO}}}$

and $\frac{DRF_{2nd_{LYSO}}}{DRF_{3rd_{LYSO}}}$, quantifies the relative detector responses and facilitates material comparison, as shown in Fig. 7.

The results indicate that tungsten provides the strongest attenuation of REs, with the response ratio approaching zero at a shielding thickness of ~15 mm. This suggests that a 15 mm thick tungsten layer can effectively block REs up to ~15 MeV, preventing their transmission to the third crystal. In addition to tungsten, materials such as lead, molybdenum, silver, and SS 304L also exhibit satisfactory filtering performance.

Despite its superior attenuation capability, tungsten is not preferred due to its couple of drawbacks, which includes strong electron backscattering, enhanced bremsstrahlung generation associated with high-Z materials and relatively difficult to machine (brittle and hard metal). Therefore, a comprehensive evaluation based on transmission, absorption characteristics, and detector response functions (DRFs) was carried out.

From this analysis, stainless steel (SS 304L) emerges as a more suitable choice, offering a balanced combination of mechanical strength, effective attenuation, reduced bremsstrahlung production compared to tungsten, low outgassing rate in ultra-high vacuum (UHV) environment and easy to machine. In contrast, molybdenum and lead are less favourable due to their mechanical brittleness, and lead particularly for its toxicity, low melting point and relatively less UHV compatibility, while silver is excluded primarily due to economic considerations.

Fig. 8 presents the comparative response of tungsten (Fig. 8a, 8b) and SS 304L (Fig. 8c, 8d) as filter materials for $10^5$ number of mono-energetic REs with an incident energy of 5 MeV using PHITS simulation. For this analysis, a simplified configuration with two scintillation crystals was employed to evaluate the filtering efficiency.

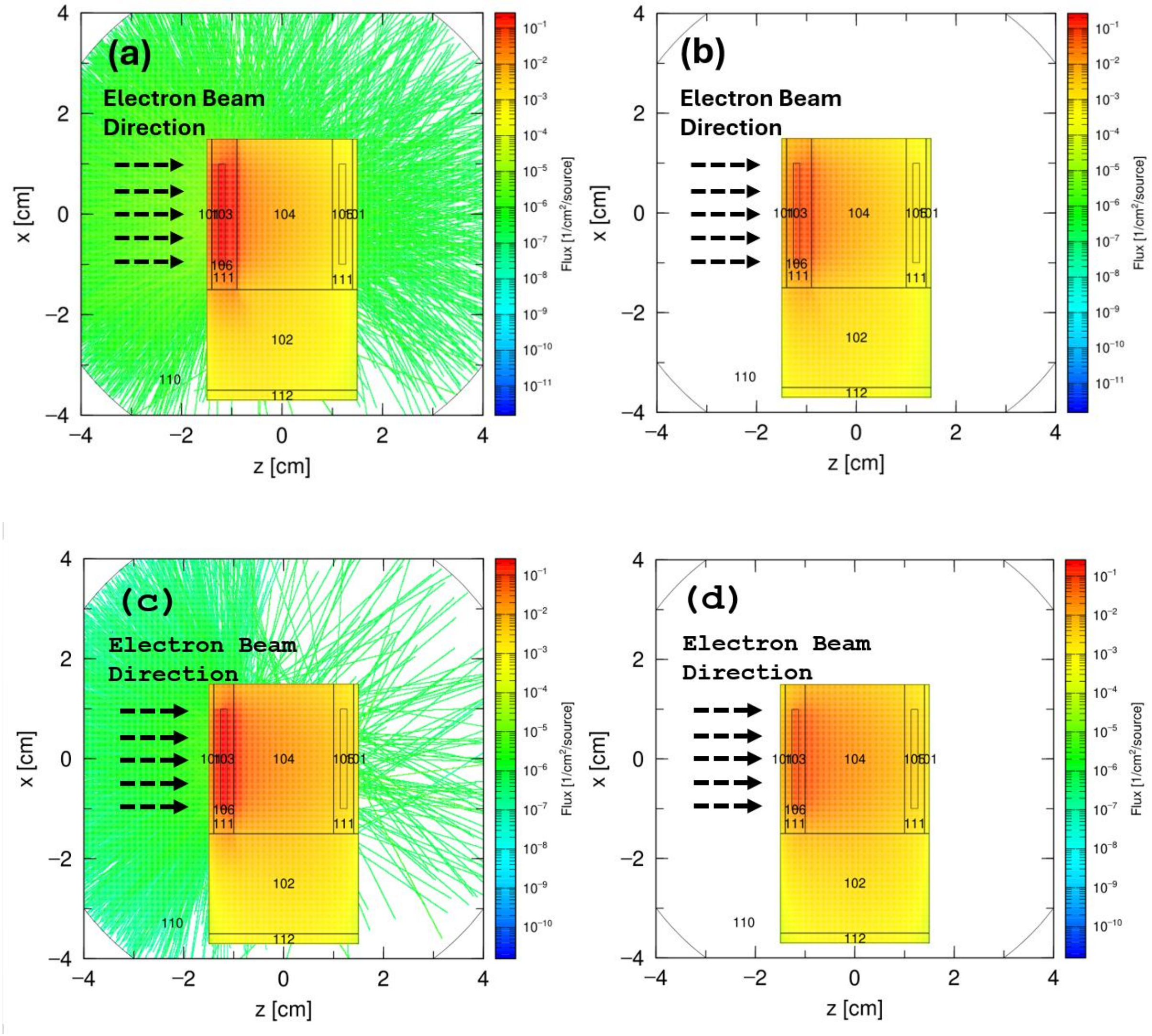

***Fig. 8. PHITS-simulated spatial distributions of electron and hard X-ray (HXR) transport through different filter materials for an incident monoenergetic 5 MeV electron beam. (a) Electron flux and (b) HXR flux for the tungsten (W) filter; (c) electron flux and (d) HXR flux for the stainless steel (SS 304L) filter. The arrows indicate the incident electron-beam direction, and the colour scales represent the corresponding particle flux distributions***

The results indicate that both materials effectively attenuate REs, preventing their transmission to the last LYSO crystal. However, as illustrated in Fig. 9, electron backscattering is significantly higher in the case of tungsten, whereas SS 304L exhibits comparatively lower backscattering by 20%.

To further suppress electron backscattering, the SS 304L filter was coupled with a 1 mm thick low-Z graphite layer. This combined configuration significantly reduced the backscattered electron fraction by approximately 65% compared to tungsten and by 58% relative to the standalone SS 304L filter.

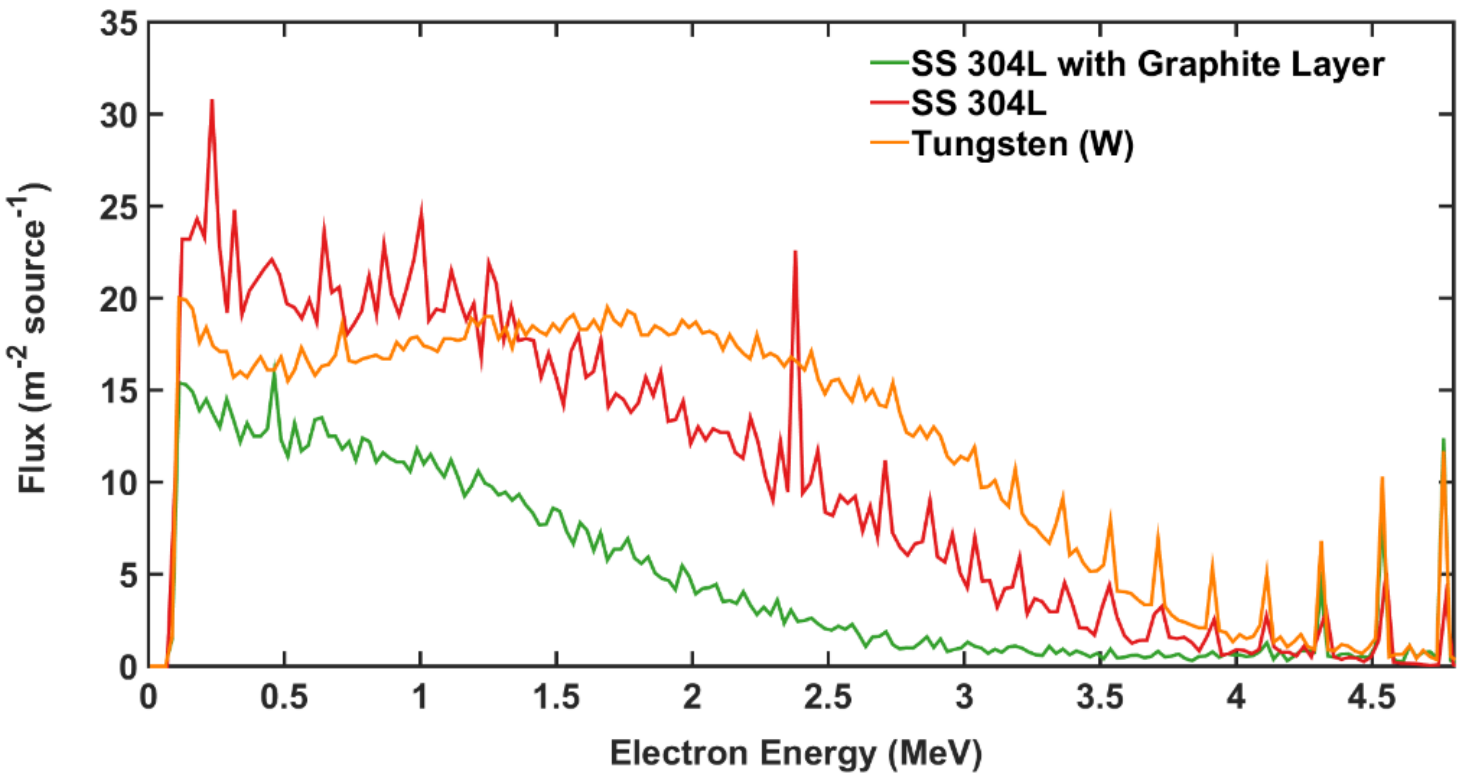

***Fig 9. Backscattered electron flux from tungsten, SS304L, and SS304L coated with a graphite layer under identical incident electron beam conditions.***

Accordingly, the final probe design incorporates SS 304L with an additional 1 mm thick graphite layer as the optimized filter structure.

## 6. Probe Head Design

The RE-probe head is directly exposed to the plasma and therefore interacts continuously with it during a plasma discharge. As a result, both thermal electrons and REs contribute to the overall heat load on the probe. The magnitude of this heat load depends on several key plasma and geometrical parameters, including electron density, electron temperature, probe surface area, shape of the RE-probe head protruding into plasma, ion sound speed, RE energy and flux, and exposure duration.

The heat flux reaching the probe surface is primarily transported along the magnetic field lines. The component of heat flux incident on the probe surface, oriented normal to the toroidal magnetic field, can be estimated using the relation [51]:

$$Q = Q_0 e^{-\frac{r}{\lambda}} cos\theta \text{ ................ } (11)$$

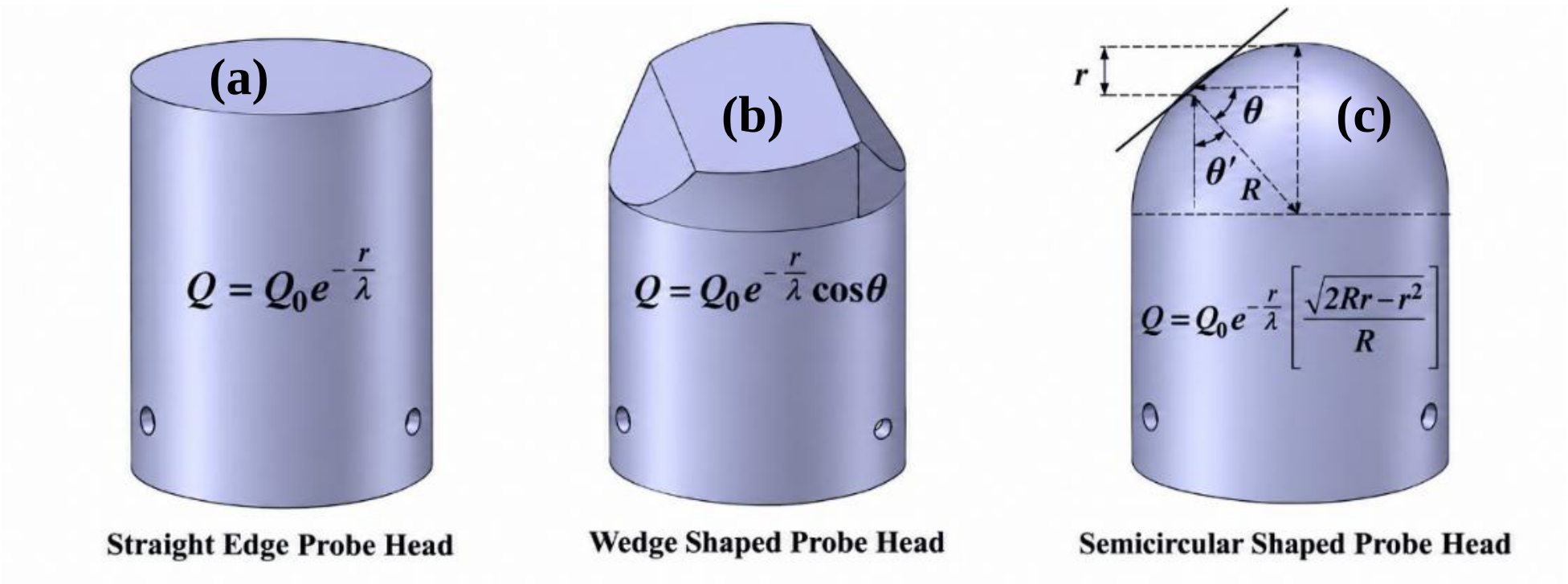

***Fig 10. Candidate probe-head geometries considered for thermal optimization: (a) flat, (b) wedge-shaped, and (c) semi-circular designs***

Where, $Q_0$ is the total heat flux, r is the radial distance from the probe edge, λ is the characteristic decay length, and $\theta$ is the angle between direction of incident heat flux which is along the toroidal magnetic field and normal to the probe surface.

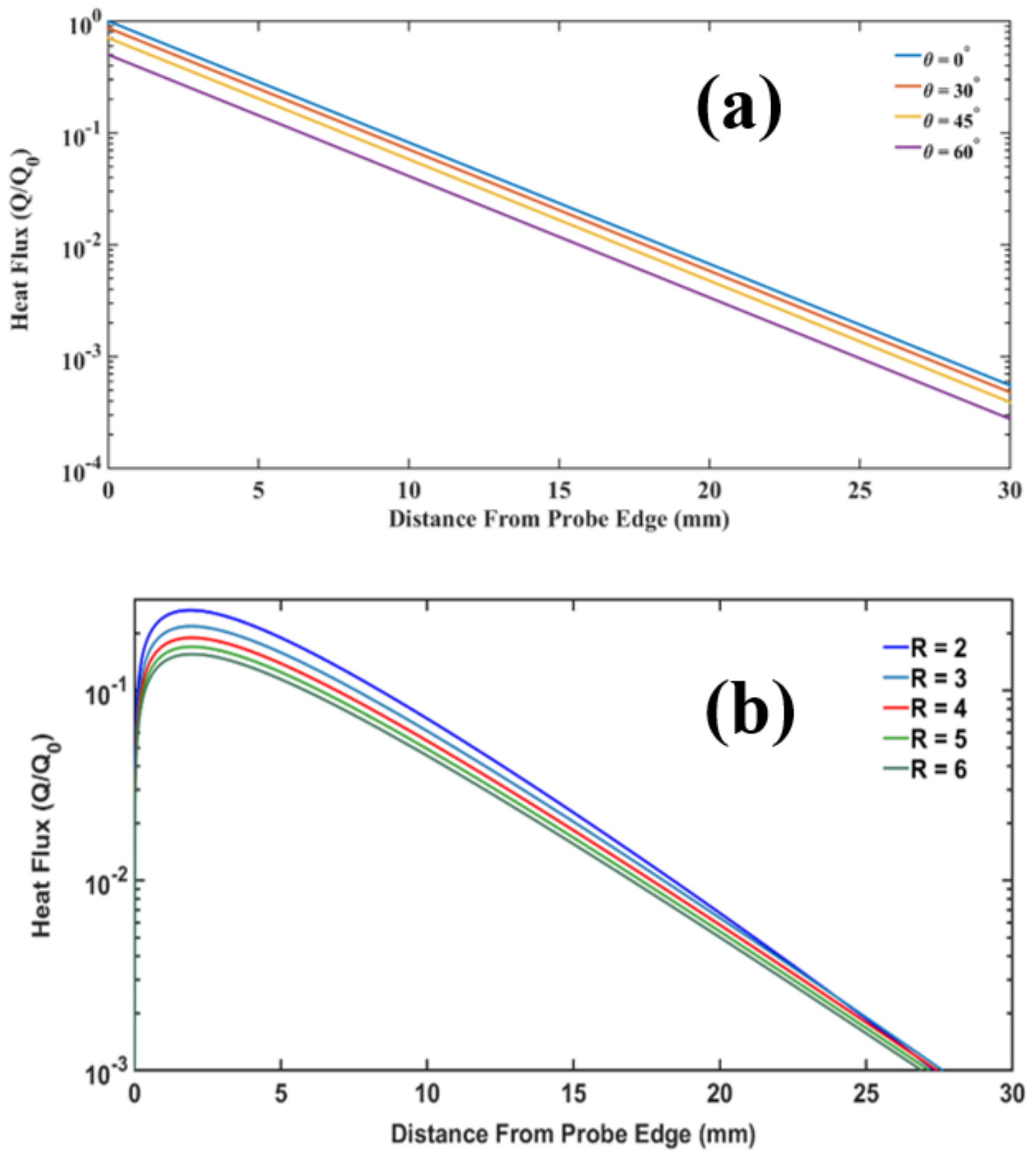

***Fig 11. Normalized heat flux distribution along the probe head for different incidence angles and probe geometries: (a) flat & wedge-shaped; (b) semi-circular***

For the present analysis, λ is taken to be 4 mm near the LCFS [49]. Using this value, the variation of normalized heat flux $\frac{Q}{Q_0}$ as a function of radial distance, r, has been evaluated. Also the probe is simulated on the basis of probe head, that how much peak temperature is getting of these probe head shape when it is placed inside 3 cm of plasma.

The influence of the probe head geometry on the thermal response was investigated, and the results are presented in Fig. 11. The analysis shows that a semi-circular (dome-shaped) probe head with a larger radius of curvature experiences a significantly lower heat load than the other geometries. The transient thermal analysis, as shown in Fig. 12, further indicates that the wedge-shaped probe ($\theta = 60^\circ$) head attains the highest peak temperature, although it also exhibits the fastest cooling rate. Despite its rapid thermal decay, the substantially higher peak temperature makes the wedge-shaped design less suitable because of the increased thermal stress and the associated risk of material degradation.

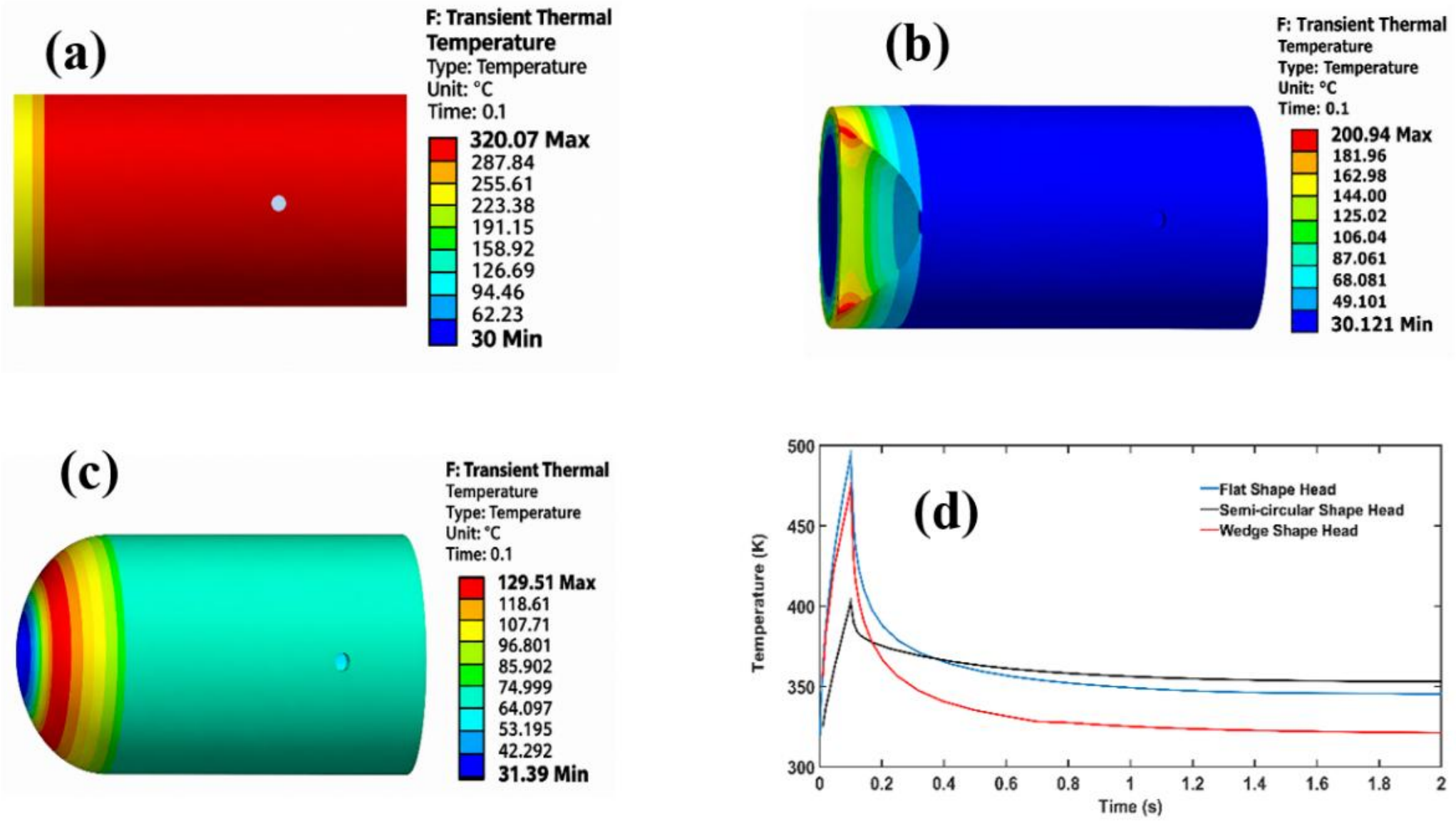

***Fig 12. ANSYS transient thermal analysis of the three probe-head geometries: (a) flat-head probe, (b) wedge-shaped probe ($\theta=60^o$), (c) semi-circular probe, and (d) comparison of the maximum temperature decay with time for the three probe-head designs***

A comparison between the straight-edge and semi-circular probe heads further demonstrates the advantages of the latter. Straight-edge geometries contain sharp edges that can enhance the charge accumulation and assist local electric field, potentially introducing electrical noise and degrading the accuracy of the measured RE flux. In contrast, the smooth surface of the semi-circular probe head minimizes these effects, providing improved electrical stability and more reliable measurements.

Considering both the thermal performance and the electrical characteristics, together with the spatial constraints imposed by the tokamak environment, a semi-circular probe head with a radius of curvature of $R = 40$ mm was selected for the final probe design. This geometry reduces the normalized heat load to approximately 10%, compared with 15–35% for the straight-edge and wedge-shaped probe heads, while simultaneously offering improved measurement reliability and structural robustness.

# 7. Ceramic Design To minimize the probability of sorting

The graphite section is electrically connected to the ceramic insulator, which in turn is connected to the stainless-steel (SS) coupler for integration with the linear feedthrough assembly. During plasma exposure, interaction with energetic plasma particles can cause erosion of the graphite surface, resulting in the deposition of graphite material on the adjacent ceramic surface. If the deposited graphite reaches the SS-coupler region and forms a continuous conductive path, it may lead to an electrical short circuit and compromise the operation of the probe. To prevent this, the ceramic surface between the graphite section and the SS coupler has been provided with a sawtooth-like grooved structure, with a groove depth of 4 mm and a spacing of 2 mm. These grooves interrupt the continuity of the deposited graphite layer and prevent the formation of a continuous conductive path across the ceramic surface. Thus, even if eroded graphite particles are deposited on the ceramic, the grooved surface significantly reduces the possibility of bridging between adjacent regions and provides protection against electrical shorting. Figure 13 shows the grooved ceramic section designed to provide this short-circuit protection.

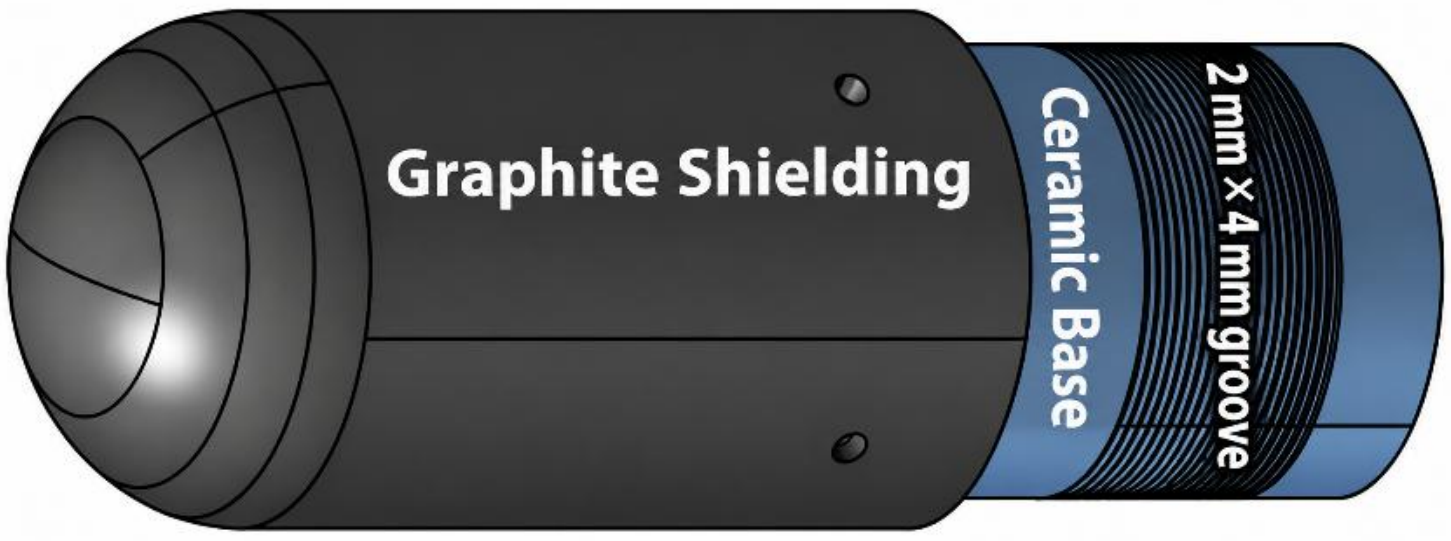

***Fig 13. Schematic of the graphite shielding and sawtooth-grooved ceramic base designed to minimize the possibility of electrical shorting due to graphite deposition during plasma exposure***

## 8. Performance assessment of the RE-probe using the PHITS code

Performance assessment of the RE flux probe carried out using PHITS code [50]. The probe shielding material is graphite, the filter material is SS 304L and the scintillation crystal is used here the LYSO(Ce). The REs will fall on LYSO(Ce) and it will generate the UV-photons in the range 420-480 nm, which will be detected by Silicon Photomultiplier (SiPM) or Multi-Pixel Photon Counter (MPPC) detector.

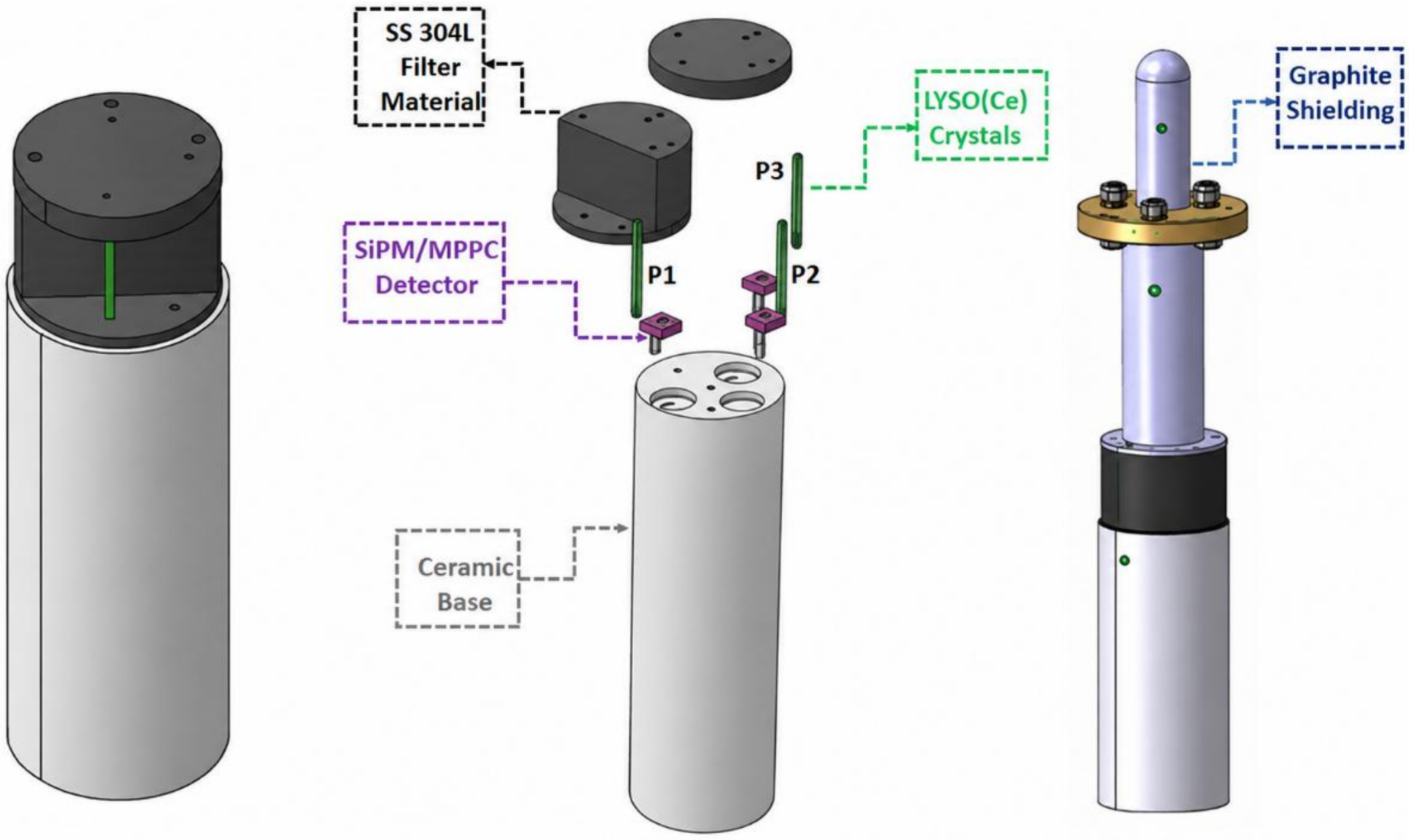

***Fig. 14 : Exploded and assembled views of the final RE flux probe design showing the graphite housing, SS304L filter structure, LYSO(Ce) scintillation crystals (P1–P3), SiPM detectors, and ceramic support assembly***

The SiPM detector will be placed just bottom of scintillator-crystal and in direct contact configuration. The schematic of the designed RE-probe assembly is shown in Fig. 14. The probe configuration and crystal positioning were optimized using Monte Carlo simulations performed with the PHITS code, taking into account electron penetration depth, HXR transport, and backscattering effects. Based on these simulations, the placement of the three scintillation crystals was finalized to enable differential detection of REs and HXRs. The measured signal intensities from the three crystals, denoted as I1, I2, and I3 can be expressed as:

$$I1 = \alpha 1.n_1 + \alpha 2.n_2 + \alpha_{HXR} \text{ ................ (12)}$$

$$I2 = \alpha 2.n_2 + \alpha_{HXR} \text{ ................ (13)}$$

$$I3 = \alpha_{HXR} \text{ ................ (14)}$$

where $n_1 \; and \; n_2$ represent the number of electrons incident on the first and second crystals, respectively, and α is the light output per electron. The third crystal detects only HXRs generated through thick-target bremsstrahlung during electron deceleration and also the tokamak background HXRs.

The above general equation will be modified based on the probe design consideration. Upto 3 MeV, no electrons will fall on the $2^{nd}$ crystal (P2), and so only the background HXR signal is getting from both P2 and P3. Thus upto 3 MeV electron beam the equation 11,12, and 13 will be modified as:

$$I1 = \alpha 1(E).n_1 + \alpha_{HXR} + \alpha_{HXR} \text{ ................ (15)}$$

$$I2 = \alpha_{HXR} \text{ ................ (16)}$$

$$I3 = \alpha_{HXR} \text{ ................ (17)}$$

Whereas, after 3 MeV the P2 get signal after electrons fall on it, and the equation modified as:

$$I1 = \alpha 1.n_1 + \alpha 2(E).n_2 + \alpha_{HXR} \text{ ................ (18)}$$

$$I2 = \alpha 2(E).n_2 + \alpha_{HXR} \text{ ................ (19)}$$

$$I3 = \alpha_{HXR} \text{ ................ (20)}$$

From the above equation it is clear that, for the $1^{st}$ crystal P1, the light output coefficient $\alpha 1$ is a function of energy for electrons of energy upto 3 MeV, and then it become independent of electron energy. For the $2^{nd}$ crystal P2, the light output coefficient $\alpha 2$ is function of energy upto 10 MeV and after that it become independent of energy.

P1: upto 3 MeV: $U1 = I1 - (I2 + I3) = \alpha 1(E).n_1 \text{ ................ (21)}$

P1 : above 3 MeV: $U1 = I1 - (I2 + I3) = \alpha 1. n_1$ ……………. (22)

P2 : $U2 = (I2 - I3) = \alpha 2(E). n_2$……………. (23)

This formulation enables effective separation of RE and HXR contributions and allows estimation of the incident RE population from the measured detector signals. In this scheme, the first crystal provides information on the total RE population, including electrons with energies below $E_{th}$, while the second crystal selectively measures REs with energies above $E_{th}$. Consequently, the difference between the signals from the first and second crystals corresponds to the population of REs with energies below $E_{th}$.

To validate this concept and to determine the threshold energy $E_{th}$, Monte Carlo simulations were performed using the PHITS code for mono-energetic beam of $10^5$ electrons ranging from 1 MeV to 20 MeV in step size of 0.5 MeV. The absorbed energy (AE) and total deposited energy in the three LYSO(Ce) crystals are presented in Fig. 15. The results show that for the first crystal (located outside the SS 304L filter), the absorbed energy increases rapidly from 1 MeV to ~ 3 MeV and then approaches saturation. For the second crystal, positioned 2.5 mm within the SS 304L filter, the absorbed energy begins to increase only after the incident electron energy exceeds ~3 MeV. In contrast, the third crystal, located 15 mm inside the filter, exhibits negligible variation in absorbed energy, confirming that it is effectively shielded from REs and responds only to HXRs. These simulations suggest the threshold energy is $E_{th} = 3MeV.$

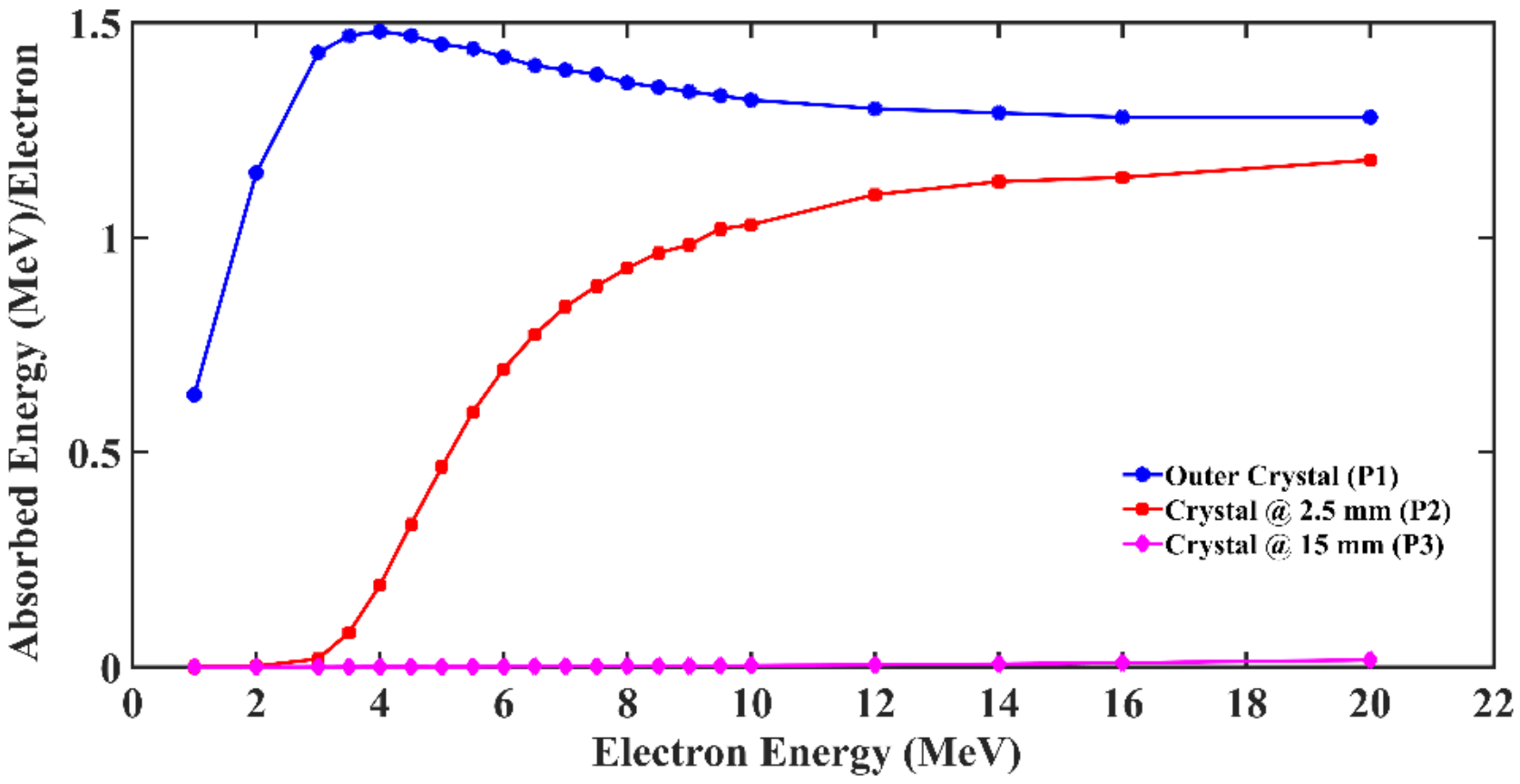

**Fig. 15 : Absorbed Energy (AE) Vs Energy of Electron**

These results indicate that the absorbed energy in the scintillation crystals becomes nearly independent of the incident electron energy beyond ~ 3 MeV for the first crystal and ~ 10 MeV for the second crystal. In this saturation regime, the absorbed energy is directly proportional to the number of incident electrons rather than their energy. The ratio of the responses of the first and second LYSO crystals, shown in Fig. 16, provides a key diagnostic parameter that enables estimation of the average energy of the incident electron beam.

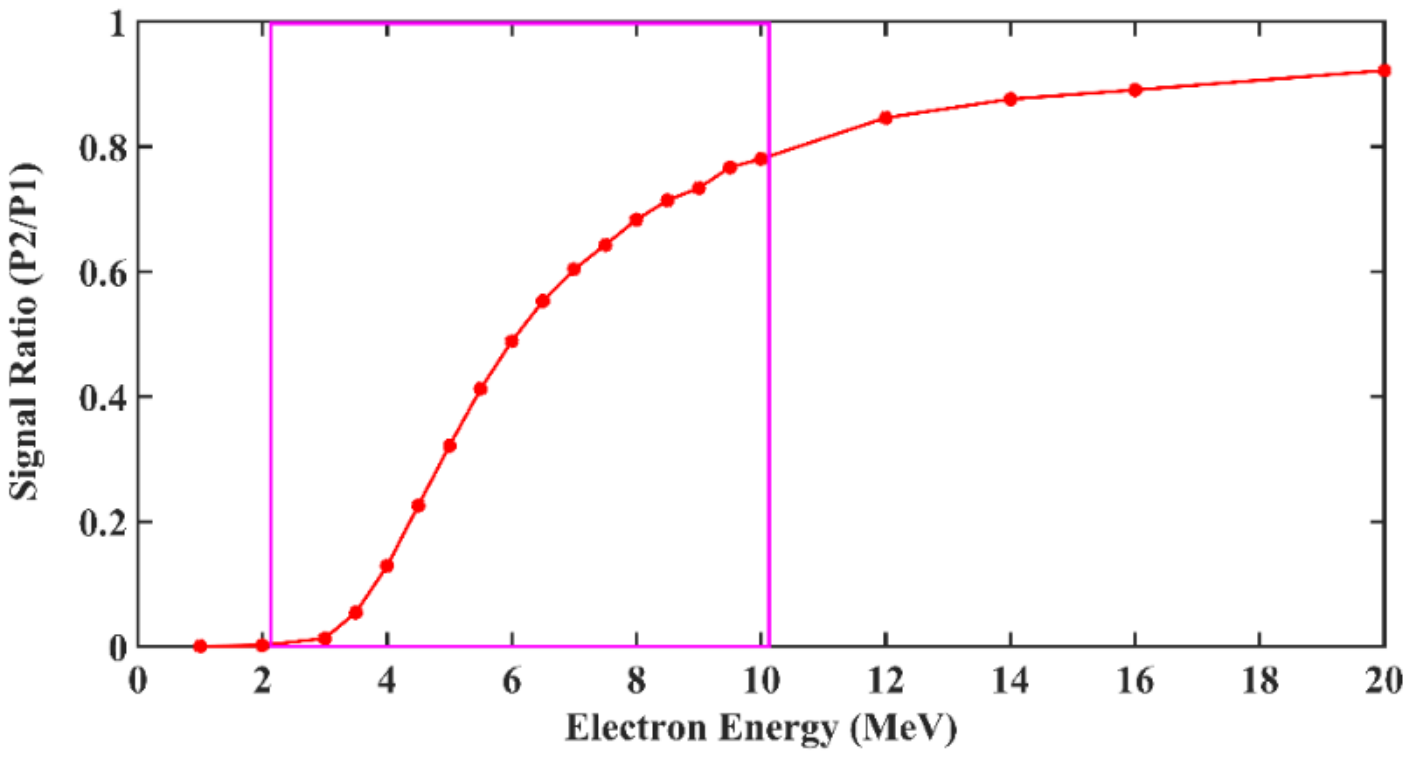

**Fig. 16 : Ratio of AE for $2^{nd}$ and $1^{st}$ LYSO crystal Vs electron energy**

After calibrating the probe with mono energetic electron beams, we can get the value of $\alpha1(E), \alpha1 \; and \; \alpha2(E)$. In real tokamak scenarios, by taking ratio of P2 and P1, we can get the average energy value of the RE-beam fall on the probe, from where we get the value of $\alpha$ corresponding to that energy for both P1 and P2. Then by using the above equations, we can estimate the total number of electrons falling on the probe as well as the number of electrons < 3MeV and > 3 MeV.

Thus, the performance assessment through simulation suggest that the probe is capable of providing three important measurements: (i) the total number of REs incident on the probe, (ii) the energy of the detected electrons (either < 3MeV or > 3MeV), and (iii) the average energy of the electron beam (up to ~ 10 MeV), after proper calibration with mono energetic electron beam which is well suited for application in the ADITYA-U tokamak.

## 9. Designed of secondary light detection system

The scintillation photons emitted by the LYSO(Ce) crystal are detected using a Silicon Photomultiplier (SiPM), also referred to as a Multi-Pixel Photon Counter (MPPC). SiPMs are solid-state photodetectors characterized by exceptionally high sensitivity and gain, typically on the order of $10^5$–$10^6$. These devices operate at relatively low bias voltages (approximately 48–53 V) while achieving photon detection efficiencies (PDE) of up to ~ 50%, with peak spectral response generally in the 400–500 nm range. Owing to their compact dimensions (e.g., 1×1 $mm^2$, 3×3 $mm^2$, and 6×6 $mm^2$), hermetic sealing, and anti-reflective surface coatings, SiPMs are well suited for integration into compact detection systems. Furthermore, their insensitivity to magnetic fields enhances their applicability in environments where conventional photomultiplier tubes are impractical. Collectively, these attributes make SiPMs highly advantageous for high-sensitivity photon detection across diverse scientific and engineering applications. For the RE flux probe, the S13360-3075CS SiPM (made by Hamamatsu) was selected based on its favorable performance characteristics. This device provides an active area of 3×3 $mm^2$ comprising 1600 microcells with a pitch of 75 µm, enabling fine spatial resolution and efficient photon counting. The ceramic packaging ensures mechanical robustness and reliable encapsulation. A high fill factor of 82% contributes to improved photon collection efficiency, while the device exhibits peak sensitivity at 450 nm with a corresponding PDE of approximately 50%. The dark count rate is typically around 500 kcps, with an upper limit of 1500 kcps under specified conditions. The terminal capacitance is approximately 320 pF, and the gain, defined as the charge produced per avalanche event relative to the elementary charge, is on the order of $4×10^6$. Additionally, optical cross-talk, arising from secondary avalanche triggering, is limited to approximately 7%, supporting low-noise operation. These characteristics collectively render the device well suited for high-resolution photon detection in low-light and magnetically constrained environments.

## 9.1 Photon detection process and efficiency from LYSO(Ce) to SiPM via isotropic photon emission

*Étendue* is a fundamental parameter that quantifies the light-gathering capability of an optical system. For the present configuration (shown in Fig. 17), the *étendue* of the system is expressed as

$$G = \frac{A_s A_d}{d^2} cos\theta \; cos\emptyset \quad \text{.......................} \; (24)$$

where, $A_s$ is the source area, $2 \times 10^{-6}\ \text{m}^2$, $A_d$ is the detector area, $3 \times 10^{-6}\ \text{m}^2$, d is the distance between the source (light emission in the LYSO(Ce) scintillator-crystal) and the SiPM detector surface, 0.01 m, $\theta$ is the angle between normal to the detector plane surface and the line of light connecting the source and the detector, and $\emptyset$ is the angle between normal to the source plane surface and the line of light connecting the source and the detector, as shown in Fig. 17.

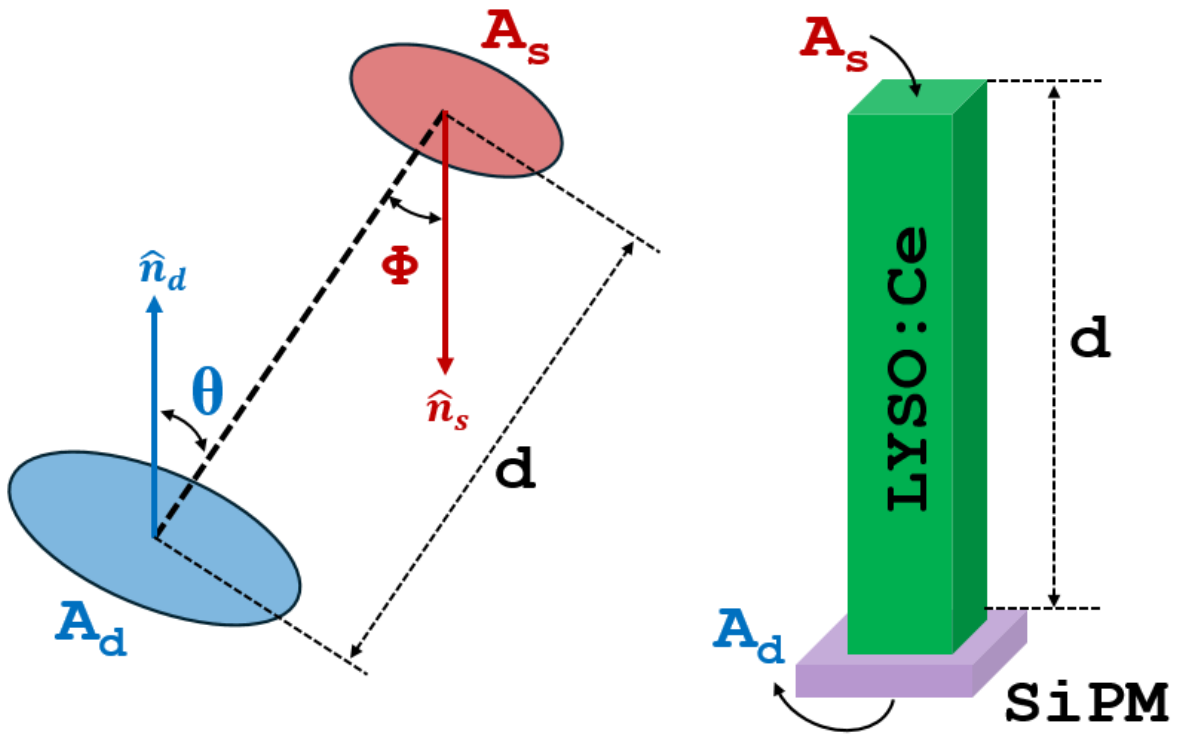

$\mathbf{A_d}$ = Area of detector (SiPM), $\mathbf{A_s}$ = Area of source (LYSO)
$\boldsymbol{\hat{n}_d}$ = Normal to SiPM surface, $\boldsymbol{\hat{n}_s}$ = Normal to LYSO surface
$\boldsymbol{\theta}$ = Angle w.r.t $\hat{n}_d$, $\boldsymbol{\Phi}$ = Angle w.r.t $\hat{n}_s$

***Fig. 17 : Schematic of LYSO and SiPM etendue***

Assuming the following conditions namely: isotropic emission inside homogeneous medium of scintillator-crystal, Planar boundaries, no surface roughness, No reflective coating, TIR treated via angular phase-space fraction, No polarization dependence, No wavelength dependence, Uniform interaction distribution along volume and perfect optical coupling to

SiPM, the following is the analytical approximation to estimate number of photons reaching to the SiPM:

$$N_{det} = N_e \times \gamma \times E_{dep} \times f \times \left(\frac{n_1^2 - n_2^2}{2n_1^2}\right) \times \left(\frac{1 - e^{-\kappa L}}{\kappa L}\right) \times \left(\frac{4n_1 n_2}{(n_1 + n_2)^2}\right) \times FF \times QE \ldots . (25)$$

Where, $N_e$ is the number of incident REs, $\gamma$ is the scintillation light yield (photons / MeV), $E_{dep}$ is the average energy deposited in the scintillator by a single RE, f is the fraction of photons reaching the detector , $n_1$ and $n_2$ are the refractive indices of the scintillator and coupling medium, κ is the optical attenuation coefficient of the scintillator material (due to optical re-absorption and photon scattering), L is the crystal length, FF is the Fill Factor of the SiPM, and QE is the Quantum Efficiency of the SiPM. $\left(\frac{1-e^{-\kappa L}}{L}\right)$ accounts for bulk optical attenuation within the crystal, and $\left(\frac{4n_1 n_2}{(n_1+n_2)^2}\right)$ corresponds to the Fresnel transmission coefficient at the scintillator–SiPM interface.

As the detector is designed, $\gamma = 33000 \text{ photons/MeV}$, $\mathrm{E_{dep}} = 1.2 \text{ MeV}, \mathrm{L} = 0.02 \text{ m}, \mathrm{n_1} \left(\text{refractive index of LYSO(Ce)}\right) = 1.81 \text{ and } \mathrm{n_2}$ (refractive index of glass) $= 1.5; \kappa = 0.33 \text{ for LYSO(Ce)}, \mathrm{FF} = 0.82 \text{ and } \mathrm{QE} = 0.5$ . To estimate the fraction of scintillation photons reaching the detector ((f)), the concept of optical throughput (étendue) is employed. Since the optical throughput of a system is constrained by the element with the smallest étendue, the photon collection fraction is approximated as the ratio of the effective system étendue to the source étendue,

$$f = \frac{G_{eff}}{G_s} \text{ …………………….. (26)}$$

Where, $G_{eff}$ is the effective etendue of the system and $G_s$ is the source ettendue. Now,

$$G_s = A_s \Omega_s = A_s \times 4\pi = (2 \times 10^{-6}) \times 4\pi = 25 \times 10^{-6} \, m^2 Sr$$

The detector etendue is calculated as $G_d = A_d \Omega_d = A_d . \frac{A_d}{d^2} = \frac{A_d^2}{d^2} = \frac{(3 \times 10^{-6})^2}{1} = 9 \times 10^{-12} \, m^2 Sr$.

The effective etendue is the minimum of source and detector etendue:

$$G_{eff} = (G_s, G_d) \min = 9 \times 10^{-12} \, m^2 Sr$$

The fraction of photons reaching the detector is $f = \frac{G_{eff}}{G_s} = \frac{9 \times 10^{-12}}{25 \times 10^{-6}} = 3.58 \times 10^{-7}$

Thus, finally we get from Eq. (25): $N_{det} = 6.7 \times 10^5$

The present analytical model includes the dominant first-order optical transport processes governing scintillation photon collection and detection. Higher-order effects such as scintillation non-proportionality, multiple internal reflections, SiPM saturation, optical crosstalk, after pulsing, temperature-dependent variations in SiPM gain and photon detection efficiency, and angular dependence of RE incidence are neglected. These effects are expected to contribute only as secondary corrections and therefore are not considered in the present design study.

The gain of the SiPM is defined as $\frac{Q}{e}$. where Q is the total charge generated and e is the elementary charge. For the present device, the gain is approximately $4 \times 10^6$. Accordingly, the total charge produced is

$$Q = Gain \times N_{det} \times e = 10^{-7} C \ ....... \ (27)$$

Now, this is the charge generated by SiPM, when $6.7 \times 10^5$ number of photons fall on SiPM. To measure this quantity physically, a current to voltage converter is used with a unity gain. The resistance and capacitor value chosen such that, the time constant of this electronics circuit is about $\tau_{RC} \sim$ 200 ns, and the full decay time is $5\ \tau_{RC}$, which is about 1 µs. Thus, the current can be estimated as

$$I = \frac{Q}{t} = \frac{10^{-7}}{1 \times 10^{-6}} = 0.1\ A \sim 100\ mA$$

The output is measured across a load resistance (R) of 10 Ω, 50 Ω and 100 Ω, the corresponding voltage is 1V, 5V and 10 V.

Under the assumptions adopted in the analytical optical model, the estimated signal corresponds to an output voltage in the approximate 1–10 V range for load resistances of 10–100 Ω. These values should be regarded as order-of-magnitude estimates rather than experimentally achievable signal amplitudes. The calculation assumes idealized optical coupling and does not explicitly account for SiPM saturation, microcell recovery, optical cross-talk, after pulsing, temperature-dependent gain, reflections from detector boundaries, wavelength-dependent response or detailed electronic bandwidth. These effects are expected to modify the absolute signal amplitude and will therefore be included in the experimental calibration and detector characterization.

# 10. Tokamak integration strategy

The integration of the RE flux probe into the ADITYA-U tokamak is illustrated schematically in the figure below. The probe has a cylindrical geometry with both length and diameter of 3 cm and is initially positioned at the Last Closed Flux Surface (LCFS). It is mounted on a fast-reciprocating drive system, enabling controlled insertion of up to 3 cm into the plasma for spatially resolved measurements of RE flux. The poloidal view of the probe location is presented in Fig. 18.

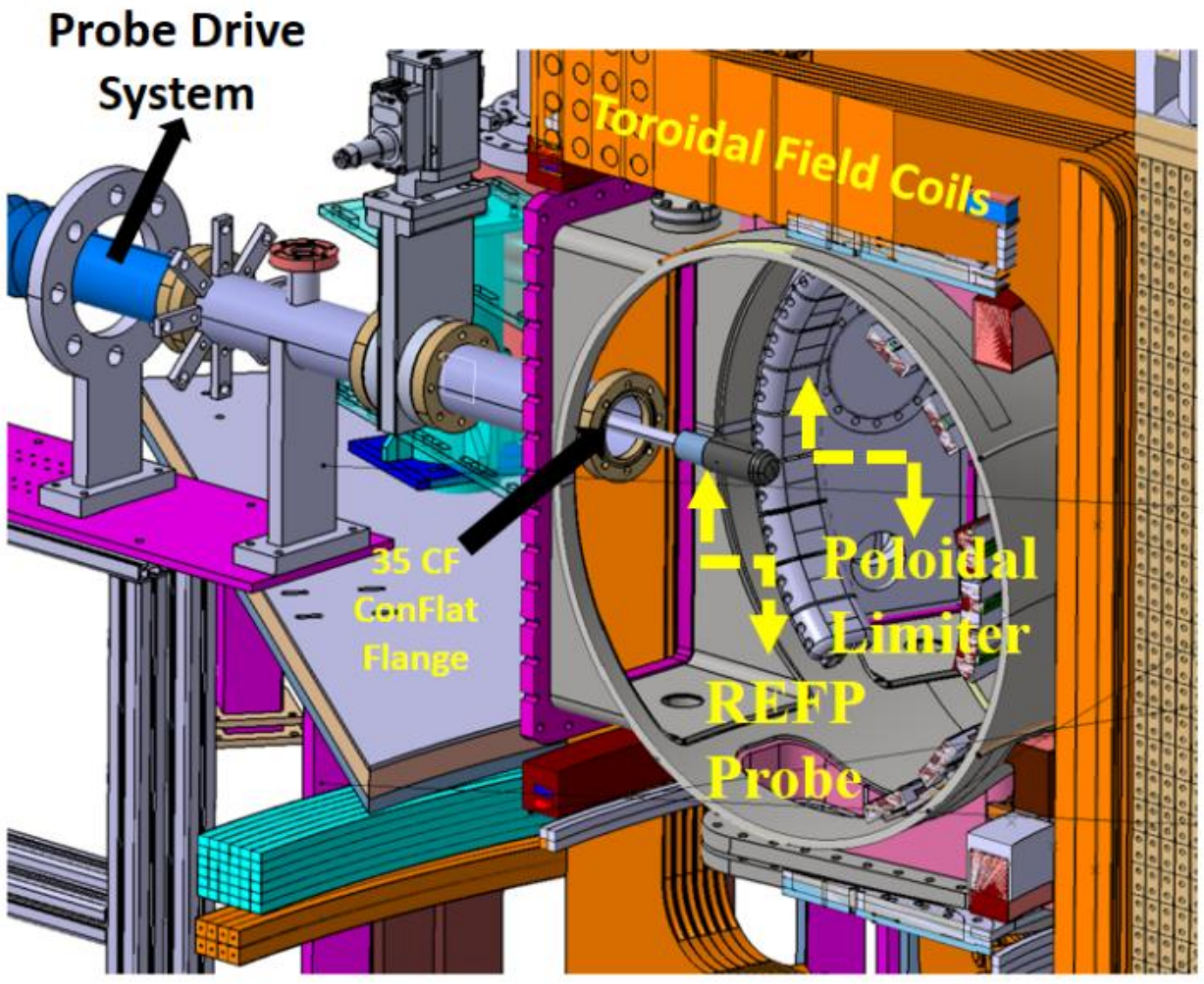

***Fig 18. Schematic of placement of the RE flux probe inside the ADITYA-U tokamak***

# 11. Proposed calibration and validation methodology

The calibration and experimental validation described in this section are proposed future measurements and have not yet been performed as part of the present design study. The purpose of the calibration is to establish the quantitative relationship between incident electron number, incident electron energy and the measured responses of the three scintillation stages. The resulting calibration coefficients will subsequently be incorporated into the detector-response model to determine the absolute RE flux and the partial energy information obtained from the differential detector signals.

The RE flux probe will be calibrated using a monoenergetic electron beam in the MeV energy range. It is envisaged to utilize high energy electron beam generation facility for this purpose. The electron source provides pulsed operation, where the number of incident electrons on the probe can be controlled by adjusting the pulse width and repetition rate. This calibration serves two primary purposes: (i) determination of the proportionality constant $\alpha$, representing the light output per incident electron, as introduced earlier, and (ii) estimation of the average energy of the electron beam from the ratio of signals from P1 and P2

The calibration procedure is designed as a systematic set of experiments in which the beam energy is varied from 1 MeV to 8 MeV in increments of 0.5 MeV. For each energy setting, the number of incident electrons is also varied over a range from $1 \times 10^5 \; to \; 9 \times 10^5$, resulting in multiple experimental conditions. In total, several distinct sets of measurements are planned to ensure statistical reliability and reproducibility.

To complement the calibration experiments study, Monte Carlo simulations using the PHITS code will be performed under identical input conditions. The simulated results will be compared with experimental observations to quantify deviations and validate the detector response model. This combined experimental and simulation approach allows robust calibration of the RE-probe and improves confidence in its performance for RE flux measurements.

A complete uncertainty budget will be established from the calibration measurements. The principal sources are expected to include the uncertainty in the number of incident electrons, electron-beam energy, detector active area, scintillator light yield, optical coupling efficiency, SiPM photon-detection efficiency and gain, electronic readout response, detector-to-detector response variation, shielding thickness and material tolerances, and the statistical uncertainty associated with the PHITS simulations and experimental counting statistics. In addition, uncertainty in the HXR-background subtraction may become important when the RE contribution is comparable to the HXR signal. The combined uncertainty will be propagated to the estimated RE flux and energy-dependent response after calibration. Thus, the present simulation results establish the expected detector response, while the absolute accuracy and precision of the measurement will be determined experimentally.

The present work is a detailed design and simulation study; therefore, the absolute measurement accuracy of the proposed RE flux probe cannot yet be established experimentally. The uncertainty in the final RE-flux measurement will arise from both detector-response and plasma-interaction effects. At the detector level, relevant contributions include the statistical uncertainty in the detected photon number, scintillator light-yield variation, optical coupling efficiency, SiPM photon-detection efficiency and gain, electronic response, and variation in the geometrical alignment of the scintillator and SiPM. The transmission and absorption of energetic electrons through the graphite and SS304L shielding also depend on material composition, density and dimensional tolerances.

A further contribution arises from the differential subtraction used to separate RE and HXR signals. Since the three detector stages have different shielding and geometrical configurations, their HXR responses will not necessarily be identical. The calibration procedure must therefore determine the relative HXR response coefficients before applying the differential subtraction. The uncertainty associated with this background correction may become significant when the RE signal is small compared with the HXR contribution.

The PHITS calculations additionally contain statistical uncertainty associated with the finite number of simulated particles, while the thermal analysis is subject to uncertainties in the plasma heat-flux distribution, material properties, boundary conditions and thermal contact between different components. These effects are not sufficient to prevent assessment of the relative performance of the proposed designs, but they limit the accuracy with which absolute detector performance can presently be predicted. Experimental calibration using controlled MeV electron beams is therefore essential for establishing the absolute response, detection efficiency, energy dependence, repeatability and combined measurement uncertainty of the final diagnostic.

## 12. Discussion

The proposed RE flux probe has been developed to meet the functional, structural, and operational requirements of the ADITYA-U tokamak environment. From a mechanical standpoint, the cylindrical geometry (3 cm in both length and diameter), combined with the use of research grade and UHV compatible graphite for the outer housing, ensures compatibility with high heat flux plasma-facing conditions while minimizing impurity generation. As the probe is not equipped with an active cooling mechanism, its insertion depth is limited to 3 cm inside the Last Closed Flux Surface (LCFS), consistent with operational constraints reported for similar tokamak probe systems.

The selection of LYSO scintillation crystals, coupled with SiPM-based readout, fulfills the requirements for high sensitivity, fast temporal response, and reliable operation in strong magnetic field environments. From a diagnostic perspective, the multi-layer detector configuration, comprising three LYSO crystals with optimized stainless-steel (SS 304L) shielding, ensures compliance with the intended measurement objectives. The first detector records the combined contribution of REs and HXRs, while the second and third detectors progressively attenuate lower-energy REs, enabling partial energy discrimination and effective separation of the HXR background. The shielding thickness is chosen such that only REs above an energy threshold of approximately 3 MeV contribute to the intermediate detector, whereas the final detector is sensitive exclusively to HXRs. This differential measurement approach enables quantitative estimation of RE flux along with possible energy-resolved characteristics.

From an optical and electronic standpoint, the design satisfies photon collection and detection requirements, as verified through étendue-based analysis and scintillation light transport considerations. The estimated signal levels, accounting for photon attenuation, detector efficiency (fill factor and photon detection efficiency), and SiPM gain, indicate that the output signal remains within a measurable range. Furthermore, the planned calibration using monoenergetic electron beams, in conjunction with PHITS simulations, ensures consistency between experimental measurements and theoretical predictions.

Overall, the analytical calculations and numerical simulations indicate that the proposed design satisfies the principal mechanical, thermal and detector-response requirements identified for its intended operation in ADITYA-U. The results support the feasibility of the multi-stage RE/HXR discrimination concept and the selected probe-head geometry. However, the absolute detector response, energy dependence, detection efficiency, repeatability and measurement uncertainty remain to be established through experimental calibration and validation.

## 13. Conclusion

This work presents a comprehensive detailed design of a RE flux probe to deploy in the ADITYA-U tokamak. The primary objective of the probe is to enable measurement of the radial flux of REs within the scrape-off layer (SOL) as well as up to 3 cm inside the plasma from LCFS. The diagnostic is designed to provide both temporal and spatial resolution of RE energy in radial direction, while also facilitating the study of RE interactions with plasma-facing components (PFCs) and the vessel wall. Furthermore, it enables investigation of the influence of key plasma parameters, such as density, temperature, loop voltage, magneto-hydrodynamic activity (MHD) and impurity influx, on RE generation, as well as the role of local and global instabilities in RE transport, diffusion, and loss mechanisms. The detection system incorporates three LYSO scintillation crystals configured for differential measurement of REs and HXRs. The first and second crystals are sensitive to both REs and HXRs, whereas the third crystal, shielded by an optimized stainless-steel barrier, detects only HXRs. By combining and subtracting signals from these detectors, the net RE contribution can be effectively isolated, enabling improved discrimination and partial energy resolution. The selection of materials including scintillators, SiPMs, probe housing, and shielding has been carefully optimized to ensure reliable operation under the harsh thermal, mechanical, and electromagnetic conditions of the tokamak environment. An order-of-magnitude estimation of the detector output signal has been presented for a range of incident RE-energy and their RE-numbers in the electron beam, the present design demonstrates its feasibility and detectability in the ADITYA-U tokamak for RE-studies.

Although the probe is developed for the tokamak application, the underlying measurement principle is not restricted to tokamak operation. With appropriate modification of the shielding, detector geometry and calibration range, the concept may be adapted to other energetic-electron environments, including accelerator-based electron beams, laboratory plasma experiments, space-plasma studies and high-energy-density plasma experiments.

## References:

[1] R. L. Tanna *et al.*, “Overview of recent experimental results from the ADITYA-U tokamak,” *Nucl. Fusion*, vol. 62, no. 4, p. 042017, Apr. 2022, doi: 10.1088/1741-4326/ac31db.

[2] R. L. Tanna *et al.*, “RE mitigation with pulsed localized vertical magnetic field perturbation in ADITYA tokamak,” *Nucl. Fusion*, vol. 63, no. 8, p. 086011, Aug. 2023, doi: 10.1088/1741-4326/acdc3a.

[3] O. Ficker *et al.*, “Losses of REs in MHD-active plasmas of the COMPASS tokamak,” *Nucl. Fusion*, vol. 57, no. 7, p. 076002, Jul. 2017, doi: 10.1088/1741-4326/aa6aba.

[4] H. Raj *et al.*, “Generation and transport of REs during sawteeth crash in the ADITYA tokamak,” *Nucl. Fusion*, vol. 58, no. 7, p. 076004, Jul. 2018, doi: 10.1088/1741-4326/aabdbf.

[5] R. Jaspers, N. J. Lopes Cardozo, A. J. H. Donné, H. L. M. Widdershoven, and K. H. Finken, “A synchrotron radiation diagnostic to observe relativistic REs in a tokamak plasma,” *Rev. Sci. Instrum.*, vol. 72, no. 1, pp. 466–470, Jan. 2001, doi: 10.1063/1.1318245.

[6] Y. X. Zhu *et al.*, “Development of a Cherenkov probe with high time resolution for RE measurements in the HL-2M tokamak,” *Fusion Eng. Des.*, vol. 199, p. 114114, Feb. 2024, doi: 10.1016/j.fusengdes.2023.114114.

[7] J. Caloud *et al.*, “Calorimetry probe for RE heat load measurement at COMPASS,” *Rev. Sci. Instrum.*, vol. 95, no. 11, p. 113512, Nov. 2024, doi: 10.1063/5.0222211.

[8] P. Nowak Vel Nowakowski *et al.*, “First results from testing of the full ITER hard x-ray monitor prototype on the ADITYA Upgrade tokamak,” *Rev. Sci. Instrum.*, vol. 97, no. 3, p. 033509, Mar. 2026, doi: 10.1063/5.0289325.

[9] S. Purohit *et al.*, “Lanthanum Bromide ($LaBr_3$ (Ce)) based hard X-ray spectroscopic diagnostic for the study of REs at Aditya Tokamak,” *J. Instrum.*, vol. 15, no. 08, pp. P08015–P08015, Aug. 2020, doi: 10.1088/1748-0221/15/08/P08015.

[10] A. E. Shevelev *et al.*, “High performance gamma-ray spectrometer for RE studies on the FT-2 tokamak,” *Nucl. Instrum. Methods Phys. Res. Sect. Accel. Spectrometers Detect. Assoc. Equip.*, vol. 830, pp. 102–108, Sep. 2016, doi: 10.1016/j.nima.2016.05.075.

[11] A. N. James, E. M. Hollmann, and G. R. Tynan, “Spatially distributed scintillator arrays for diagnosing RE transport and energy behavior in tokamaks,” *Rev. Sci. Instrum.*, vol. 81, no. 10, p. 10E306, Oct. 2010, doi: 10.1063/1.3475710.

[12] V. Siju *et al.*, “Investigating the occurrence and predictability of pitch angle scattering events at ADITYA-Upgrade tokamak with the electron cyclotron emission radiometer,” *Plasma Sci. Technol.*, vol. 26, no. 11, p. 115101, Nov. 2024, doi: 10.1088/2058-6272/ad62aa.

[13] J. Poley-Sanjuán *et al.*, “First velocity-space resolved measurements of relativistic electron losses in a magnetically confined plasma,” *Nucl. Fusion*, vol. 65, no. 11, p. 114001, Nov. 2025, doi: 10.1088/1741-4326/ae10c8.

[14] X. D. Du *et al.*, “Development of the first relativistic electron loss probe with pitch and energy resolution in the DIII-D tokamak,” *Plasma Phys. Control. Fusion*, vol. 67, no. 3, p. 035008, Mar. 2025, doi: 10.1088/1361-6587/adab19.

[15] T. Kudyakov *et al.*, “Spatially and temporally resolved measurements of REs in the TEXTOR tokamak,” *Nucl. Fusion*, vol. 48, no. 12, p. 122002, Dec. 2008, doi: 10.1088/0029-5515/48/12/122002.

[16] S. Pahari *et al.*, “Micro-particle injection experiments in ADITYA-U tokamak using an inductively driven pellet injector,” *Nucl. Fusion*, vol. 64, no. 5, p. 056007, May 2024, doi: 10.1088/1741-4326/ad2b5f.

[17] Jagabandhu Kumar, Santosh P. Pandya, Udaya Maurya, Varsha Siju, Umesh Nagora, P. K. Sharma, K. K. Ambulkar, B. K. Shukla, Raju Daniel, J. Ghosh, G. Rutherford; Lower hybrid wave-driven non-thermal electron-generated hard x rays from ADITYA-U tokamak: Measurement and modeling study through synthetic diagnostics. Phys. Plasmas 1 July 2026; 33 (7): 072515. https://doi.org/10.1063/5.0337049.

[18] V. Siju *et al.*, “Investigating the occurrence and predictability of pitch angle scattering events at ADITYA-Upgrade tokamak with the electron cyclotron emission radiometer,” *Plasma Sci. Technol.*, vol. 26, no. 11, p. 115101, Nov. 2024, doi: 10.1088/2058-6272/ad62aa.

[19] B. N. Breizman, P. Aleynikov, E. M. Hollmann, and M. Lehnen, “Physics of REs in tokamaks,” *Nucl. Fusion*, vol. 59, no. 8, p. 083001, Aug. 2019, doi: 10.1088/1741-4326/ab1822.

[20] Jaspers RJE. *Relativistic runaway electrons in tokamak plasmas*. PhD thesis, Technische Universiteit Eindhoven, Eindhoven, The Netherlands, 1995. ISBN: 90-386-0474-2. https://doi.org/10.6100/IR431410.

[21] H. Dreicer, “Electron and Ion Runaway in a Fully Ionized Gas. I,” *Phys. Rev.*, vol. 115, no. 2, pp. 238–249, Jul. 1959, doi: 10.1103/PhysRev.115.238.

[22] A. Stahl, E. Hirvijoki, J. Decker, O. Embréus, and T. Fülöp, “Effective Critical Electric Field for Runaway-Electron Generation,” *Phys. Rev. Lett.*, vol. 114, no. 11, p. 115002, Mar. 2015, doi: 10.1103/PhysRevLett.114.115002.

[23] R. D. Gill, B. Alper, A. W. Edwards, L. C. Ingesson, M. F. Johnson, and D. J. Ward, “Direct observations of REs during disruptions in the JET tokamak,” *Nucl. Fusion*, vol. 40, no. 2, pp. 163–174, Feb. 2000, doi: 10.1088/0029-5515/40/2/302.

[24] M. N. Rosenbluth et al., “RE beam dynamics at low plasma density in DIII-D: energy distribution, current profile, and internal instability,” *Nucl. Fusion*, vol. 60, no. 5, p. 056004, Apr. 2020, doi: 10.1088/1741-4326/ab78c7.

[25] A. Patel *et al.*, “Numerical Study on the Effect of Plasma Density on RE Suppression in the ADITYA-U Tokamak,” *IEEE Trans. Plasma Sci.*, vol. 50, no. 6, pp. 1445–1453, Jun. 2022, doi: 10.1109/TPS.2022.3152082.

[26] R. Goswami, J.-F. Artaud, and ADITYA Team, “An enhanced tokamak startup model,” *Phys. Plasmas*, vol. 24, no. 1, p. 012508, Jan. 2017, doi: 10.1063/1.4973826.

[27] K. M. Patel *et al.*, “Design, construction, integration and installation of plasma facing components of limiter & divertor of ADITYA-U tokamak,” *Fusion Eng. Des.*, vol. 222, p. 115520, Jan. 2026, doi: 10.1016/j.fusengdes.2025.115520.

[28] T. Macwan *et al.*, “Gas-puff induced cold pulse propagation in ADITYA-U tokamak,” *Nucl. Fusion*, vol. 61, no. 9, p. 096029, Sep. 2021, doi: 10.1088/1741-4326/ac189b.

[29] Dhyani P, Ghosh J, Sathyanarayana K, Praveenlal VE, Gautam P, Shah M, Tanna RL, Kumar P, Chavda C, Patel NC. A set-up for a biased electrode experiment in ADITYA tokamak. *Measurement Science and Technology*. 2014;25(10):105903. https://doi.org/10.1088/0957-0233/25/10/105903

[30] P. Dhyani *et al.*, “Study of REs in GOLEM Tokamak,” *J. Instrum.*, vol. 14, no. 09, pp. C09029–C09029, Sep. 2019, doi: 10.1088/1748-0221/14/09/C09029.

[31] M. Rabinski *et al.*, “Development of a Cherenkov-type diagnostic system to study REs within the COMPASS tokamak,” *J. Instrum.*, vol. 12, no. 10, pp. C10014–C10014, Oct. 2017, doi: 10.1088/1748-0221/12/10/C10014.

[32] Y. Zhang *et al.*, “SOLPS-ITER simulation of W limiter start-up on ITER,” *Nucl. Fusion*, vol. 65, no. 5, p. 056035, May 2025, doi: 10.1088/1741-4326/adcd85.

[33] H. Zohm *et al.*, “Overview of ASDEX upgrade results in view of ITER and DEMO,” *Nucl. Fusion*, vol. 64, no. 11, p. 112001, Nov. 2024, doi: 10.1088/1741-4326/ad249d.

[34] X. Ji *et al.*, “Optimization and Update of EAST In-Vessel Components in 2011,” *Plasma Sci. Technol.*, vol. 15, no. 3, pp. 277–281, Mar. 2013, doi: 10.1088/1009-0630/15/3/17.

[35] W. R. Wampler, P. C. Stangeby, J. G. Watkins, D. A. Buchenauer, D. L. Rudakov, and C. P. C. Wong, “Measurements of net erosion and redeposition of molybdenum in DIII-

D,” *J. Nucl. Mater.*, vol. 438, pp. S822–S826, Jul. 2013, doi: 10.1016/j.jnucmat.2013.01.178.

[36] S. Lahiri *et al.*, “Study on characterization of outgassing of graphite,” presented at the CARBON MATERIALS 2012 (CCM12): Carbon Materials for Energy Harvesting, Environment, Nanoscience and Technology, Mumbai, India, 2013, pp. 38–42. doi: 10.1063/1.4810029.

[37] Z. Khan, D. C. Raval, and S. George, “Out-gassing measurement of air-baked SS 304L material by pressure-rise method,” *Mater. Today Proc.*, vol. 44, pp. 512–517, 2021, doi: 10.1016/j.matpr.2020.10.207.

[38] Yoshikawa H, Gomay J, Sugiyama Y, Tazima T. Outgassing rates before, during and after bake-out for various vacuum and first wall candidate materials of a large tokamak device. *Proc. 7th Int. Vacuum Congr. and 3rd Int. Conf. Solid Surfaces*, Vienna, Austria, 1977, 1:367–370.

[39] G. D. Tommasi, “Investigation of corrosion-erosion phenomena in primary cooling circuits of reactor components”: https://hdl.handle.net/11577/3512951

[40] J. Romazanov *et al.*, “Beryllium erosion and redeposition in ITER H, He and D–T discharges,” *Nucl. Fusion*, vol. 62, no. 3, p. 036011, Mar. 2022, doi: 10.1088/1741-4326/ac4776.

[41] A. Kirschner *et al.*, “Erosion estimates for the divertor and main wall components from STEP,” *Nucl. Fusion*, vol. 63, no. 12, p. 126055, Dec. 2023, doi: 10.1088/1741-4326/ad067d.

[42] D. M. Goebel *et al.*, “Erosion of graphite by high flux hydrogen plasma bombardment,” *Nucl. Fusion*, vol. 28, no. 6, pp. 1041–1052, Jun. 1988, doi: 10.1088/0029-5515/28/6/007.

[43] International Commission on Radiation Units and Measurements (ICRU), “Key Data for Ionizing-Radiation Dosimetry: Measurement Standards and Applications,” *J. ICRU*, vol. 14, no. 1, 2014, doi: 10.1093/jicru/ndw043.

[44] L. Shook, T. A. Laplace, M. S. Boswell, E. D. Bourret, S. E. Derenzo, and B. L. Goldblum, “Scintillator Library: A database of inorganic and organic scintillator properties,” *Nucl. Instrum. Methods Phys. Res. Sect. Accel. Spectrometers Detect. Assoc. Equip.*, vol. 1075, p. 170389, Jun. 2025, doi: 10.1016/j.nima.2025.170389.

[45] T. Kudyakov, K. H. Finken, M. Jakubowski, M. Lehnen, Y. Xu, and O. Willi, “Spectral measurements of REs by a scanning probe in the TEXTOR tokamak,” *Rev. Sci. Instrum.*, vol. 79, no. 10, p. 10F126, Oct. 2008, doi: 10.1063/1.2953594.

[46] D. E. Groom and S. R. Klein, “Passage of particles through matter,” *Eur. Phys. J. C*, vol. 15, no. 1–4, pp. 163–173, Mar. 2000, doi: 10.1007/BF02683419.

[47] S. K. Allison and S. D. Warshaw, “Passage of Heavy Particles through Matter,” *Rev. Mod. Phys.*, vol. 25, no. 4, pp. 779–817, Oct. 1953, doi: 10.1103/RevModPhys.25.779.

[48] National Institute of Standards and Technology, “ESTAR, PSTAR, and ASTAR: computer programs for calculating stopping-power and range tables for electrons, protons, and helium ions,” National Institute of Standards and Technology, Gaithersburg, MD, NIST IR 4999, 1992. doi: 10.6028/NIST.IR.4999.

[49] SK Injamul Hoque et al, “Favorable modifications of Scrape-Off Layer (SOL) heat flux width through pulsed fuelling in ADITYA-U Tokamak.” arxiv: https://doi.org/10.48550/arXiv.2508.00339.

[50] T. Sato *et al.*, “Overview of particle and heavy ion transport code system PHITS,” *Ann. Nucl. Energy*, vol. 82, pp. 110–115, Aug. 2015, doi: 10.1016/j.anucene.2014.08.023.

[51] S.B. BHATT, N. VENKATARAMANI and Y.C. SAXENA, “LIMITERS FOR TOKAMAK ADITYA”, Technical Report at Institute for Plasma Research, Gandhinagar, India, IPR/TR-54/94, Date: May 1994.